\documentclass[letterpaper,journal]{IEEEtran}

\usepackage{amsmath,amssymb,amsfonts,amsthm,mathtools,bm}
\usepackage{array,booktabs,multirow,tabularx}
\usepackage[caption=false,font=normalsize,labelfont=sf,textfont=sf]{subfig}
\usepackage{textcomp}
\usepackage{stfloats}
\usepackage{verbatim}
\usepackage{graphicx}
\usepackage{cite}
\usepackage{microtype}
\usepackage{url}
\usepackage{balance}
\usepackage[hidelinks]{hyperref}
\graphicspath{{figures/}}
\allowdisplaybreaks[2]
\newtheorem{theorem}{Theorem}
\newtheorem{proposition}{Proposition}
\newtheorem{corollary}{Corollary}
\newtheorem{lemma}{Lemma}
\newtheorem{assumption}{Assumption}
\theoremstyle{definition}

\theoremstyle{remark}

\newcommand{\R}{\mathbb{R}}
\newcommand{\E}{\mathbb{E}}
\newcommand{\Cov}{\operatorname{Cov}}
\newcommand{\tr}{\operatorname{tr}}
\newcommand{\Ad}{\operatorname{Ad}}
\newcommand{\ad}{\operatorname{ad}}

\newcommand{\SO}{\mathrm{SO}}
\newcommand{\SE}{\mathrm{SE}}

\newcommand{\norm}[1]{\left\lVert#1\right\rVert}
\newcommand{\trans}{\mathsf{T}}

\newcommand{\Sym}{\operatorname{Sym}}
\newcommand{\vex}{\operatorname{vee}}

\hypersetup{pdftitle={Higher-Order Uncertainty Propagation for Correlated Poses on Matrix Lie Groups},pdfauthor={}}

\begin{document}

\title{Higher-Order Uncertainty Propagation \\ for Correlated Poses on Matrix Lie Groups}

\author{Xiao Meng Christine Zhu%
\thanks{Laboratory for Computational Sensing and Robotics, Johns Hopkins University, Baltimore, MD 21218, USA. Email: \texttt{xzhu83@jhu.edu}.}}

\IEEEaftertitletext{\vspace{-8pt}}
\maketitle

\begin{abstract}
Uncertainty in a relative pose depends on the errors in both
transformations and on their correlation. Prior work has studied
correlated pose composition and higher-order Baker--Campbell--Hausdorff
(BCH) expansions. However, matching only the mean and covariance of
the composed pose logarithm does not, in general, preserve the mean
and variance of a subsequent nonlinear observation. We identify the
missing statistic and derive explicit fourth-order observation errors
caused by its omission. For two jointly centered Gaussian Lie-algebra
perturbations on matrix Lie groups, this statistic is the leading
third central-moment tensor of the composed logarithm. We derive
this tensor and express the omitted observation mean and variance
terms as contractions with the observation derivatives. Under local
smoothness and moment assumptions, this tensor and the pose mean
and covariance coefficients determine both observation moments
through fourth order. Gaussian replacement preserves these moments
for every admissible smooth scalar observation if and only if the
tensor vanishes. The results extend to vector observations and
singular input covariances. An exact point-to-plane calculation
illustrates the variance error. Further examples include spherical
and sinusoidal residual fields and intrinsic distance between
correlated uncertain endpoints on a sinusoidal cylindrical surface.
\end{abstract}


\section{Introduction}
\IEEEPARstart{U}{ncertainty} in a relative pose depends on the errors in both transformations and on their correlation. In tool--surface registration, for example, shared calibration or estimation errors affect both poses. The composed transformation may then be used to evaluate a signed distance or another residual at a tool point. Predicting the residual mean and variance requires propagating the joint pose distribution through both composition and the observation map.

When the composed pose is used in a nonlinear observation, the required statistics depend on both the composition and the observation map. Jointly Gaussian input perturbations need not give a Gaussian composed logarithm. In particular, its third central moment can have a fourth-degree leading term and contribute to the observation moments at the same degree.

After frame transport, the model is
\begin{equation}
 Z_\epsilon=\log\!\left(\exp(\epsilon\widehat X)
                       \exp(\epsilon\widehat V)\right)^\vee,
 \qquad r_\epsilon=\psi(Z_\epsilon).
 \label{eq:intromodel}
\end{equation}
Here $X,V$ are jointly centered Gaussian vectors, $\epsilon$ is a dimensionless noise scale, and $\psi$ is a smooth scalar map in logarithmic coordinates. Hat and vee identify coordinate vectors and Lie-algebra matrices.

\subsection{Contributions}
For the two-input BCH model, the results are as follows:
\begin{enumerate}
 \item We derive the leading third central-moment tensor $\mathcal T$ of the composed logarithm from the joint input covariance.

  \item We derive the differences between the direct and Gaussian observation moments. Their fourth-degree coefficients satisfy
 \begin{equation}
  \Delta\mu_4=\tfrac16K:\mathcal T,\qquad
         \Delta v_4=g_aH_{bc}\mathcal T_{abc}.
  \label{eq:contribution}
 \end{equation}
 Here $\Delta\mu_4=\mu_4-\mu_4^{\rm G}$ and $\Delta v_4=v_4-v_4^{\rm G}$ compare the direct and Gaussian fourth-degree coefficients. The arrays $g,H,K$ are the first three derivatives of $\psi$ at zero, a colon denotes full contraction, and repeated indices are summed. These corrections, together with the pose mean and covariance coefficients, determine the moments of every admissible scalar observation through fourth degree. Agreement for all such observations is equivalent to $\mathcal T=0$. Polarization gives the corresponding vector-output cross-covariances.
 \item We establish local remainder estimates and a positive semidefinite covariance completion for singular inputs. We also derive an exact point-to-plane example and apply the formulas on a product group to intrinsic distance between correlated endpoints.
\end{enumerate}
Section~\ref{sec:related} reviews related work. Sections~\ref{sec:background}--\ref{sec:surface} introduce the model and derive the pose and observation moments. Section~\ref{sec:closurediagnostic} gives the Gaussian closure results. Geometric examples and computational considerations follow in Sections~\ref{sec:geometry} and~\ref{sec:discussion}.

\section{Related Work}\label{sec:related}

The BCH formula relates moments of pose perturbations to moments of their composition. Wang and Chirikjian~\cite{wang2008nonparametric} studied mean and covariance propagation for independent distributions on motion groups. Barfoot and Furgale~\cite{barfoot2014associating} developed higher-order formulas for independent Gaussian pose perturbations in exponential coordinates. Mangelson et al.~\cite{mangelson2020characterizing} treated jointly Gaussian perturbations and retained cross-covariances in composition, inversion, and relative-pose calculations. Their BCH and raw second-moment expansions include fourth-degree terms and identify Isserlis' theorem for their evaluation. These calculations describe the statistics of the composed pose. The question here is which of those statistics must be retained when the pose becomes the input to a nonlinear observation.

Barfoot and Furgale~\cite{barfoot2014associating} also considered nonlinear camera observations with uncertain poses and landmarks. Such observations involve both a rigid-motion action and a nonlinear measurement map. Their derivatives therefore depend on the complete map from the original perturbations to the measured quantity. In the present setting, a second operation enters between pose composition and observation: the composed logarithm may be replaced by a Gaussian with matching mean and covariance. We compare this route with direct propagation of the joint input law. This comparison separates the effects of the nonlinear observation from the information lost in the intermediate Gaussian replacement.

Taylor expansion expresses observation moments in terms of input moments and derivatives of the observation~\cite{gu2021nonlinear}. For non-Gaussian inputs, generalized unscented transformations retain selected higher moments~\cite{ebeigbe2025generalized}, while moment-closure methods specify relations between retained and unresolved moments~\cite{kuehn2015closure}. Here the original Lie-algebra perturbations are jointly Gaussian, but their composed logarithm need not be Gaussian. Its third central moment has a fourth-degree leading term, which contributes to the observation mean and variance at the same degree as the fourth-degree pose corrections. We compute this tensor from the joint covariance and express the observation terms discarded by Gaussian replacement through contractions with the observation derivatives. The resulting formulas give a criterion for preserving both moments through fourth degree for every admissible smooth observation.

Moment calculations also arise in continuous-time propagation and changes of reference. Ye et al.~\cite{ye2025unimodular} derived evolution equations for the mean, covariance, and higher moments on unimodular matrix Lie groups. The calculation below instead starts from a finite composition with a specified joint input law. The nominal group element determines the logarithmic coordinates in which these moments are expressed. Ge et al.~\cite{ge2024fusion} studied changes of reference in Gaussian fusion, including coordinate-Jacobian approximations and curvature corrections. We use a deterministic nominal shift to track the logarithmic mean and covariance through fourth degree before evaluating the subsequent observation.

\section{From Pose Uncertainty to Observation Uncertainty}\label{sec:background}

\subsection{Pose and Point Perturbations}
A rigid transformation $T=(R,t)$ maps $p\in\R^3$ to $q=Rp+t$. Let $\bar T$ be a deterministic nominal transformation and $\bar q=\bar Rp+\bar t$ the nominal point.

The local pose error has six coordinates: three translational and three rotational. In the left convention,
\begin{equation}
 T_\epsilon=\exp(\epsilon\widehat X)\bar T.
 \label{eq:background-left}
\end{equation}
The random vector $X$ has a fixed distribution, while $\epsilon$ changes its amplitude. With $x=(\rho,\phi)\in\R^6$,
\begin{equation}
 \begin{aligned}
 \exp(\widehat x)&=\begin{bmatrix}\exp(\phi^\wedge)&J(\phi)\rho\\0&1\end{bmatrix},\\
 J(\phi)&=\int_0^1\exp(s\phi^\wedge)\,ds.
 \end{aligned}
\end{equation}
Here $\rho$ has length units, $\phi$ is a rotation vector in radians, $a^\wedge b=a\times b$ for three-vectors, and $s$ is an integration variable. In general $J(\phi)\rho\ne\rho$. Rotational error also displaces a point according to its position relative to the rotation origin.

If $T_{WT}$ and $T_{WS}$ map tool and surface coordinates into a world frame, then $T_{WS}^{-1}T_{WT}$ maps tool coordinates into surface coordinates. A shared registration error may partly cancel in this relative transformation.

\subsection{From an Input Model to Output Statistics}
For a random input $x$ and deterministic map $f$, uncertainty propagation computes or approximates the moments of $f(x)$ from the distribution of $x$. This distribution is treated as given, for example by a calibration or registration model.

For a centered perturbation $\delta x$ about a nominal value $\bar x$, the linear approximation is
\begin{equation}
 f(\bar x+\delta x)\approx f(\bar x)+J_f\delta x,
 \qquad J_f=Df(\bar x).
\end{equation}
The resulting mean and covariance are $f(\bar x)$ and $J_f\Cov(\delta x)J_f^\trans$, where $Df$ denotes the derivative. These expressions are exact for affine $f$.

For example, if $U\sim\mathcal N(0,1)$ and $f(x)=x^2$, then
\begin{equation}
 \E f(\epsilon U)=\epsilon^2,\qquad
 \operatorname{Var}(f(\epsilon U))=2\epsilon^4.
\end{equation}
Here $Df(0)=0$, so linearization misses the leading variance.

\subsection{Gaussianity, Independence, and Approximation Order}
A centered Gaussian input may be anisotropic and correlated, including translation--rotation dependence within a pose and dependence between poses. For jointly Gaussian input vectors, a zero cross-covariance is equivalent to independence.

Order is measured in the dimensionless amplitude $\epsilon$. A linear response to a centered input has covariance of order $\epsilon^2$; a quadratic response can have mean of order $\epsilon^2$ and variance of order $\epsilon^4$. We retain moment coefficients through fourth degree in $\epsilon$.

The \emph{input Gaussian model} specifies the joint law of the original perturbations. The \emph{Gaussian closure} replaces the composed logarithm by a Gaussian with matching mean and covariance. These give the two propagation routes

\begin{align}
 (X,V)&\longmapsto Z_\epsilon\longmapsto\psi(Z_\epsilon),
 \label{eq:route-direct}\\
 (X,V)&\longmapsto
   \bigl(\E Z_\epsilon,\Cov(Z_\epsilon)\bigr)
   \longmapsto Z_\epsilon^{\rm G}
   \longmapsto\psi(Z_\epsilon^{\rm G}).
 \label{eq:route-gaussian}
\end{align}
The superscript $\rm G$ denotes Gaussian replacement. Theorems~\ref{thm:surface} and~\ref{thm:closure} give the observation moments and their difference. Corollary~\ref{cor:sufficiency} characterizes agreement for all admissible scalar observations.

\section{Model, Notation, and Validity}\label{sec:setup}
\subsection{Lie-Algebra Coordinates}
Let $G$ be a finite-dimensional matrix Lie group with algebra basis $e_1,\ldots,e_n$, where $n=\dim G$. The maps $\widehat x=\sum_i x^ie_i$ and $(\widehat x)^\vee=x$ identify coordinate vectors and algebra matrices. The matrix bracket is $[M,N]=MN-NM$; its coordinate form and structure constants are
\begin{equation}
 [e_i,e_j]=c_{ij}^{\ k}e_k,\qquad
 [x,y]^k=c_{ij}^{\ k}x^iy^j.
 \label{eq:bracket}
\end{equation}
The linear map $\ad_x$ is defined by $\ad_xy=[x,y]$; its matrix entries are $(\ad_x)^k_{\ j}=c_{ij}^{\ k}x^i$.

Repeated indices are summed over their stated range, regardless of index height. Coordinate indices run from $1$ to $n$; latent indices in polynomial contractions run from $1$ to $2n$. An overbar is a deterministic nominal value and $\trans$ denotes transpose. Expectations, centered covariance and scalar variance are denoted by $\E,\Cov,\operatorname{Var}$, with
\begin{equation}
 \Cov(x)=\E[(x-\E x)(x-\E x)^\trans].
\end{equation}
$I_d$ is the $d\times d$ identity, $\tr$ is matrix trace, and $\|\cdot\|$ is the Euclidean norm in fixed coordinate scaling. The notation $C^6$ means six times continuously differentiable, and $\succeq0$ means positive semidefinite. Table~\ref{tab:notation} collects the input notation; Table~\ref{tab:momentnotation} lists the moment quantities and Table~\ref{tab:geometrynotation} the geometric quantities. 

For $G=\SE(3)$, $n=6$ and $x=(\rho,\phi)$ stacks translation in meters and rotation-vector coordinates in radians. For $a\in\R^3$, $a^\wedge b=a\times b$. Then
\begin{equation}
 \widehat x=\begin{bmatrix}\phi^\wedge&\rho\\0&0\end{bmatrix},\qquad
 T=\begin{bmatrix}R&t\\0&1\end{bmatrix}\in\SE(3),
 \label{eq:se3hat}
\end{equation}
where $R\in\SO(3)$ is a rotation and $t\in\R^3$ a translation. In particular,
\begin{equation}
 [(\rho,\phi),(\sigma,\omega)]
 =(\phi\times\sigma-\omega\times\rho,\;\phi\times\omega).
 \label{eq:se3bracket}
\end{equation}
The exponential translation is $J(\phi)\rho$; see Appendix~\ref{app:localization}. Translation and rotation coordinates use a fixed scaling throughout the asymptotic analysis.

\subsection{Joint Perturbations and Frame Transport}
We use left multiplicative perturbations
\begin{equation}
 T_1=\exp(\epsilon\widehat X)\bar T_1,\qquad
 T_2=\exp(\epsilon\widehat Y)\bar T_2,
 \label{eq:input}
\end{equation}
with $X,Y\in\R^n$ jointly centered Gaussian. The marginal covariances are $\Sigma_X,\Sigma_Y$ and the cross block is $\Sigma_{XY}=\E[XY^\trans]$. The fixed joint covariance is positive semidefinite, possibly singular. It permits anisotropy, within-pose translation--rotation correlation, and between-pose correlation. The dimensionless $\epsilon\to0$ scales the noise amplitude while preserving its covariance shape.

Define $(\Ad_Tx)^\wedge=T\widehat xT^{-1}$ and let $\mathsf A_{\rm tr}=\Ad_{\bar T_1}$. With $V=\mathsf A_{\rm tr}Y$ and $\bar T=\bar T_1\bar T_2$,
\begin{equation}
 T_1T_2=\exp(\epsilon\widehat X)\exp(\epsilon\widehat V)\bar T.
 \label{eq:composition}
\end{equation}
The transported Gaussian model is
\begin{equation}
 \begin{gathered}
 w=\begin{bmatrix}X\\V\end{bmatrix},\qquad
 S=\Cov(w)=\begin{bmatrix}\Sigma_X&C\\C^\trans&\Sigma_V\end{bmatrix},\\
 \Sigma_V=\mathsf A_{\rm tr}\Sigma_Y\mathsf A_{\rm tr}^\trans,
 \qquad C=\Sigma_{XY}\mathsf A_{\rm tr}^\trans.
 \end{gathered}\label{eq:transport}
\end{equation}
Here $C=\E[XV^\trans]$. The covariance of $\epsilon w$ is $\epsilon^2S$. A right perturbation $\bar T_i\exp(\epsilon\widehat\delta_i)$ must first be converted to left coordinates $\Ad_{\bar T_i}\delta_i$, transforming both marginal and cross blocks. For $T=(R,t)$ and the ordering in \eqref{eq:se3hat},
\begin{equation}
 \Ad_T=\begin{bmatrix}R&t^\wedge R\\0&R\end{bmatrix}.
\end{equation}

Correlation can arise from a common Gaussian source: $X=F_Xu+\eta_X$, $Y=F_Yu+\eta_Y$, with independent centered Gaussian $u\in\R^d$, $\eta_X,\eta_Y\in\R^n$ and deterministic $F_X,F_Y\in\R^{n\times d}$. If $\Omega=\Cov(u)\in\R^{d\times d}$, then $\Sigma_{XY}=F_X\Omega F_Y^\trans$. These covariance blocks specify the input model for propagation.

\subsection{Localization and the Small-Noise Limit}\label{sec:validity}
The output is the local log coordinate
\begin{equation}
 Z_\epsilon=\log\!\left(\exp(\epsilon\widehat X)
                       \exp(\epsilon\widehat V)\right)^\vee.
 \label{eq:logoutput}
\end{equation}
The logarithmic moments refer to $\bar T$. To control the Gaussian tails outside the local chart, assume the following.

\begin{assumption}[Actual pose coordinates]\label{ass:pose}
The random vector $Z_\epsilon$ is measurable and agrees with the smooth local map in \eqref{eq:logoutput} whenever $\|\epsilon w\|\le r$ for a fixed sufficiently small $r>0$. For some fixed $\epsilon_0>0$,
\begin{equation}
 \sup_{0<\epsilon\le\epsilon_0}\E\|Z_\epsilon\|^6<\infty.
 \label{eq:sixthmomentbound}
\end{equation}
\end{assumption}
For $\SO(3)$, $\SE(2)$ and $\SE(3)$, Appendix~\ref{app:localization} establishes this condition for the principal rotational logarithm with a measurable cut-locus representative. On other matrix groups, Assumption~\ref{ass:pose} specifies the required global moment condition.

\begin{lemma}[Localized Gaussian moments]\label{lem:localization}
Let $w$ be a fixed centered Gaussian vector, possibly singular, and let $F$ be a vector-valued $C^6$ map near zero. Suppose actual outputs $F_\epsilon$ agree with $F(\epsilon w)$ on a fixed ball and satisfy $\sup_{\epsilon\le\epsilon_0}\E\|F_\epsilon\|^p<\infty$ for some real $p>j$, where $j$ is a positive integer. Then the raw $j$th moment equals the expectation of the degree-four Taylor polynomial of $F^{\otimes j}$, with remainder $O(\epsilon^6)$. Odd-degree expectations vanish.
\end{lemma}
Here $F^{\otimes j}$ is the $j$-fold outer product. Appendix~\ref{app:localization} gives the proof. Taking $p=6$ gives pose raw moments through order five; taking $p=4$ gives the first two observation moments. Gaussian symmetry removes the fifth-degree terms, while local $C^6$ regularity gives the sixth-order remainder.

A remainder $O(\epsilon^6)$ is bounded by a fixed constant times $\epsilon^6$ for sufficiently small $\epsilon$, with covariance, nominal poses, observation parameters and coordinate scaling held fixed.

\begin{table}[t]
\centering\small
\caption{Coordinates and joint input model. Covariances describe the unscaled inputs.}
\label{tab:notation}
\begin{tabularx}{\columnwidth}{@{}>{\raggedright\arraybackslash}p{.27\columnwidth}>{\raggedright\arraybackslash}X@{}}
\toprule Symbol & Meaning and dimension\\\midrule
$G,\allowbreak\allowbreak\ n$ & Group and algebra dimension; $n=6$ on $\SE(3)$.\\
$e_i,\allowbreak\allowbreak\ c_{ij}^{\ k}$ & Algebra basis and bracket constants; see \eqref{eq:bracket}.\\
$\widehat x,\allowbreak\allowbreak\ (\cdot)^\vee$ & Coordinate--algebra maps; $x\in\R^n$.\\
$\ad_x,\allowbreak\allowbreak\ \Ad_T$ & Bracket and frame-transport maps, both $n\times n$.\\
$T=(R,t),\allowbreak\allowbreak\ \bar T$ & Actual and nominal pose; $T=(R,t)$ on $\SE(3)$.\\
$\rho,\allowbreak\phi,\allowbreak\allowbreak\ x=(\rho,\allowbreak\phi)$ & $\SE(3)$ translation/rotation coordinates, each $3$-D; m/rad.\\
$X,Y,V$ & Gaussian inputs; $V=\mathsf A_{\rm tr}Y\in\R^n$.\\
$\mathsf A_{\rm tr}$ & $\Ad_{\bar T_1}$, the $n\times n$ composition transport.\\
$\Sigma_X,\allowbreak\allowbreak\Sigma_Y,\allowbreak\allowbreak\Sigma_V$ & Input marginal covariances, $n\times n$.\\
$\Sigma_{XY},\allowbreak\allowbreak\ C$ & $\E[XY^\trans]$ and $\E[XV^\trans]$, $n\times n$.\\
$w,\allowbreak\allowbreak\ S$ & Stacked input $\R^{2n}$; joint covariance $2n\times2n$.\\
$\epsilon,\allowbreak\epsilon_0$ & Dimensionless noise scale and fixed upper scale.\\
$\mathsf B,U,W,\allowbreak C_{UW}$ & Relative-pose inputs and cross block; Sec.~\ref{sec:relativepose}.\\
$J(\phi)$ & Exponential translation Jacobian, $3\times3$; Sec.~\ref{sec:background}.\\
\bottomrule
\end{tabularx}
\end{table}

\section{Pose Moments and Mixed Statistics}\label{sec:pose}
\begin{table}[t]
\centering\small
\caption{Pose and observation moments. Coefficients exclude their powers of $\epsilon$.}
\label{tab:momentnotation}
\begin{tabularx}{\columnwidth}{@{}>{\raggedright\arraybackslash}p{.27\columnwidth}>{\raggedright\arraybackslash}X@{}}
\toprule Symbol & Meaning and dimension\\\midrule
$Z_\epsilon,Z_j$ & Composed log and degree-$j$ BCH coefficients, $n$-vectors.\\
$m_2,\allowbreak m_4$ & Mean coefficients $\E Z_2,\allowbreak\E Z_4\in\R^n$.\\
$C_2,\allowbreak C_4$ & Centered covariance coefficients, $n\times n$.\\
$L,Q,R^a_{pqr}$ & Polynomial arrays for $Z_1,Z_2,Z_3$; see \eqref{eq:lqr}.\\
$M_{pqrs}$ & Gaussian fourth raw moment; see \eqref{eq:wick}.\\
$A,B$ & $\E[Z_1Z_3^\trans]$, $\E[Z_2Z_2^\trans]$; $n\times n$.\\
$D_{abc},P_{abcd}$ & Mixed and fourth raw tensors, $n^3$ and $n^4$ entries.\\
$\mathcal T$ & Third central-moment coefficient, $n^3$ entries at degree four.\\
$\psi,\allowbreak r_\epsilon,\allowbreak r_0$ & Scalar log-coordinate map, actual output, and $\psi(0)$.\\
$g,H,K,\allowbreak\Phi$ & Derivatives of $\psi$ at zero, through order four.\\
$\mu_2,\allowbreak\mu_4$ & Scalar mean coefficients; units of $r_\epsilon$.\\
$v_2,\allowbreak v_4$ & Variance coefficients; squared output units; $v_4$ is signed.\\
$\chi_{13},\allowbreak\chi_{22}$ & $\E[r_1r_3]$ and $\E[r_2^2]$, scalar raw moments.\\
$Z_\epsilon^{\rm G},\allowbreak r_\epsilon^{\rm G}$ & Gaussian comparison log and output, $n$-vector/scalar.\\
$\Delta\mu_4,\allowbreak\Delta v_4$ & Direct-minus-Gaussian fourth-degree mean/variance gaps.\\
\bottomrule
\end{tabularx}
\end{table}

\subsection{BCH Expansion and Centering}
The homogeneous BCH coefficients are
\begin{align}
 Z_\epsilon&=\epsilon Z_1+\epsilon^2Z_2+\epsilon^3Z_3
                  +\epsilon^4Z_4+O(\epsilon^5),\label{eq:bch}\\
 Z_1&=X+V,\qquad Z_2=\tfrac12[X,V],\label{eq:bch12}\\
 Z_3&=\tfrac1{12}\bigl([X,[X,V]]+[V,[V,X]]\bigr),\label{eq:bch3}\\
 Z_4&=-\tfrac1{24}[V,[X,[X,V]]].\label{eq:bch4}
\end{align}
The remainder in \eqref{eq:bch} is pointwise and local. Moment remainders below use the smooth expansion through degree five and Lemma~\ref{lem:localization}. Each $Z_j$ is homogeneous of degree $j$ in $w$, so all odd total-degree expectations vanish.

\subsection{Derivation of the Quadratic BCH Term}\label{sec:bchguide}
The quadratic BCH coefficient follows by comparing the matrix exponential series.

Write $\widehat Z_\epsilon=\epsilon(\widehat X+\widehat V)+\epsilon^2\widehat Z_2+\cdots$. Expanding the two exponentials and multiplying gives the second-degree matrix coefficient
\begin{equation}
 \tfrac12\widehat X^2+\widehat X\widehat V+\tfrac12\widehat V^2.
\end{equation}
Expanding the single exponential of $\widehat Z_\epsilon$ gives instead
\begin{equation}
 \widehat Z_2+\tfrac12(\widehat X+\widehat V)^2.
\end{equation}
Equality of the two coefficients requires
\begin{equation}
 \widehat Z_2=\tfrac12(\widehat X\widehat V-\widehat V\widehat X)
            =\tfrac12[\widehat X,\widehat V].
\end{equation}
Taking vee gives $Z_2=[X,V]/2$. Higher-degree coefficient matching yields the nested brackets in $Z_3$ and $Z_4$. Expectations are then evaluated under the joint Gaussian law.

Before combining the errors, we also need the adjoint transport in \eqref{eq:composition}. Conjugation of the exponential gives
\begin{equation}
 \bar T_1\exp(\epsilon\widehat Y)\bar T_1^{-1}
 =\exp\bigl(\epsilon(\Ad_{\bar T_1}Y)^\wedge\bigr).
\end{equation}
Inserting $\bar T_1^{-1}\bar T_1$ before the second nominal factor gives \eqref{eq:composition}. Both perturbations are then expressed in the same frame.

\begin{theorem}[Centered pose moments]\label{thm:pose}
Under the joint Gaussian model and Assumption~\ref{ass:pose},
\begin{align}
 \E Z_\epsilon&=\epsilon^2m_2+\epsilon^4m_4+O(\epsilon^6),\label{eq:mean}\\
 \Cov(Z_\epsilon)&=\epsilon^2C_2+\epsilon^4C_4+O(\epsilon^6),\label{eq:cov}
\end{align}
where
\begin{align}
 m_2^k&=\tfrac12c_{ij}^{\ k}C_{ij},\label{eq:m2}\\
 m_4^k&=-\tfrac1{24}c_{ij}^{\ \alpha}c_{\ell\alpha}^{\ \beta}c_{m\beta}^{\ k}
 \bigl((\Sigma_X)_{i\ell}(\Sigma_V)_{jm}\nonumber\\
 &\hspace{28mm}+C_{ij}C_{\ell m}+C_{im}C_{\ell j}\bigr),\label{eq:m4}\\
 C_2&=\Sigma_X+\Sigma_V+C+C^\trans,\label{eq:c2}\\
 C_4&=A+A^\trans+B-m_2m_2^\trans,\label{eq:c4}
\end{align}
with $A=\E[Z_1Z_3^\trans]$ and $B=\E[Z_2Z_2^\trans]$. The bracket indices in \eqref{eq:m4}, including $\alpha,\beta$, range from $1$ to $n$.
\end{theorem}
\begin{proof}
The mean of $Z_2$ gives \eqref{eq:m2}. In $Z_4$, expand
\begin{equation}
 [V,[X,[X,V]]]^k
 =c_{m\beta}^{\ k}c_{\ell\alpha}^{\ \beta}c_{ij}^{\ \alpha}
          V^mX^\ell X^iV^j.
\end{equation}
Isserlis' identity~\cite{isserlis1918formula} pairs the four Gaussian factors as
\begin{equation}
 \E[X^iV^jX^\ell V^m]
 =(\Sigma_X)_{i\ell}(\Sigma_V)_{jm}
       +C_{ij}C_{\ell m}+C_{im}C_{\ell j},
\end{equation}
proving \eqref{eq:m4}. The second-degree raw second moment is $\E[Z_1Z_1^\trans]=C_2$, and its fourth-degree term is $A+A^\trans+B$. Subtracting the mean outer product gives $-m_2m_2^\trans$ at degree four. Lemma~\ref{lem:localization} justifies the remainder orders.
\end{proof}
The covariance uses $Z_1,Z_2,Z_3$, while the mean also requires $Z_4$.

\subsection{Explicit Gaussian Contractions}
Let $E_X=[I_n\;0]$ and $E_V=[0\;I_n]$, so $X=E_Xw$ and $V=E_Vw$. Define polynomial arrays
\begin{align}
 L^a_p&=(E_X)^a_p+(E_V)^a_p,\\
 Q^a_{pq}&=\tfrac14c_{ij}^{\ a}
   \bigl((E_X)^i_p(E_V)^j_q+(E_X)^i_q(E_V)^j_p\bigr),\\
 R^a_{pqr}&=\tfrac1{12}\Sym_{pqr}\!\left[
 c_{i\ell}^{\ a}c_{jk}^{\ \ell}
 \left((E_X)^i_p(E_X)^j_q(E_V)^k_r\right.\right.\nonumber\\
 &\hspace{33mm}\left.\left.+(E_V)^i_p(E_V)^j_q(E_X)^k_r\right)\right].
 \label{eq:lqr}
\end{align}
Here $a,i,j,k,\ell$ are algebra indices, $p,q,r,s$ below are latent indices, and $\Sym$ averages all six permutations of its three latent indices. Thus $L,Q,R$ have dimensions $n\times2n$, $n\times(2n)^2$ and $n\times(2n)^3$, respectively, with
\begin{equation}
 Z_1^a=L^a_pw^p,\quad Z_2^a=Q^a_{pq}w^pw^q,\quad
 Z_3^a=R^a_{pqr}w^pw^qw^r.
\end{equation}
For $S=\Cov(w)$, the fourth raw Gaussian moment is
\begin{equation}
 M_{pqrs}=S_{pq}S_{rs}+S_{pr}S_{qs}+S_{ps}S_{qr}.
 \label{eq:wick}
\end{equation}
This identity holds for singular as well as nonsingular Gaussians. It evaluates the shared pose and observation statistics:
\begin{align}
 A_{ab}&=\E[Z_1^aZ_3^b]=L^a_pR^b_{qrs}M_{pqrs},\nonumber\\
 B_{ab}&=\E[Z_2^aZ_2^b]=Q^a_{pq}Q^b_{rs}M_{pqrs},\nonumber\\
 D_{abc}&=\E[Z_1^aZ_1^bZ_2^c]=L^a_pL^b_qQ^c_{rs}M_{pqrs},\nonumber\\
 P_{abcd}&=\E[Z_1^aZ_1^bZ_1^cZ_1^d]
                  =L^a_pL^b_qL^c_rL^d_sM_{pqrs}.
 \label{eq:contractions}
\end{align}
$A,B$ are $n\times n$ matrices; $D$ and $P$ are tensors of orders three and four. The matrix $A$ need not be symmetric, $B$ is symmetric, $D$ is symmetric in its first two indices and $P$ is fully symmetric.

\subsection{Covariance Expansion}\label{sec:degreeaccounting}
Expanding the raw second moment gives
\begin{align}
 Z_\epsilon Z_\epsilon^\trans
 ={}&\epsilon^2Z_1Z_1^\trans \nonumber\\
 &+\epsilon^3(Z_1Z_2^\trans+Z_2Z_1^\trans)\nonumber\\
 &+\epsilon^4(Z_1Z_3^\trans+Z_3Z_1^\trans+Z_2Z_2^\trans)
 +\cdots .
\end{align}
The cubic terms have zero expectation. At fourth degree, the linear--cubic and quadratic--quadratic products remain. Products involving $Z_4$ first occur at degree five, whose expectation vanishes.

The mean outer product begins at fourth degree:
\begin{equation}
 (\E Z_\epsilon)(\E Z_\epsilon)^\trans
 =\epsilon^4m_2m_2^\trans+O(\epsilon^6).
\end{equation}
Thus $C_4$ subtracts $m_2m_2^\trans$, while $m_4$ enters the fourth-degree observation mean.

Since $c_{ij}^{\ k}=-c_{ji}^{\ k}$,
\begin{equation}
 m_2^k=\tfrac14c_{ij}^{\ k}(C_{ij}-C_{ji}).
\end{equation}
A symmetric cross block therefore gives zero second-degree log mean.

\begin{table}[t]
\centering\small
\caption{Terms needed at fourth perturbation degree.}
\label{tab:orders}
\begin{tabular}{@{}lll@{}}\toprule
Output & BCH coefficients & Observation derivatives\\\midrule
Pose mean & $Z_1$--$Z_4$ & None\\
Pose covariance & $Z_1$--$Z_3$ & None\\
Observation mean & $Z_1$--$Z_4$ & $g,H,K,\Phi$\\
Observation variance & $Z_1$--$Z_3$ & $g,H,K$\\\bottomrule
\end{tabular}
\end{table}

\subsection{Gaussian Pairings}
Equation~\eqref{eq:wick} has exactly three Gaussian pairings. For the quadratic term, they give
\begin{align}
 B_{ab}={}&Q^a_{pq}Q^b_{rs}S_{pq}S_{rs}
           +Q^a_{pq}Q^b_{rs}S_{pr}S_{qs}\nonumber\\
          &+Q^a_{pq}Q^b_{rs}S_{ps}S_{qr}.
\end{align}
The first term is $m_2^am_2^b$, because $m_2^a=Q^a_{pq}S_{pq}$. Symmetry of $Q$ in its input indices makes the other two equal. Consequently
\begin{equation}
 B_{ab}-m_2^am_2^b=2Q^a_{pq}Q^b_{rs}S_{pr}S_{qs}.
 \label{eq:quadraticcov}
\end{equation}
This is the covariance of $Z_2$ and is positive semidefinite. The complete $C_4$ can have negative directions because it also contains $A+A^\trans$.

Similarly, the three pairings in the linear--cubic product are equal after the input indices of $R$ are symmetrized:
\begin{equation}
 A_{ab}=3L^a_pR^b_{qrs}S_{pq}S_{rs}.
 \label{eq:linearubic}
\end{equation}
The symmetry of $Q$ and $R$ gives the factors two and three in these equivalent Wick contractions.

The mixed third tensor can be written as
\begin{equation}
 D_{abc}=(C_2)_{ab}m_2^c
          +2L^a_pL^b_qQ^c_{rs}S_{pr}S_{qs}.
 \label{eq:Daccounting}
\end{equation}
The second term is due to dependence between the linear and quadratic BCH coefficients. This dependence gives the third central-moment coefficient in the closure theorem.
\subsection{Specialization to \texorpdfstring{$\SO(3)$}{SO(3)}}\label{sec:so3}
Under $[x,y]=x\times y$, let $\vex$ invert the skew matrix map. Then
\begin{align}
 m_2&=\tfrac12\vex(C^\trans-C),\label{eq:so3m2}\\
 m_4&=\tfrac1{24}\bigl\{-\vex([\Sigma_X,\Sigma_V])
       +\vex((C^\trans)^2-C^2)\nonumber\\
     &\hspace{27mm}+\tr(C)\vex(C^\trans-C)\bigr\}.\label{eq:so3m4}
\end{align}
The brackets in \eqref{eq:so3m4} are matrix commutators, and each argument of $\vex$ is skew-symmetric. When $C$ is symmetric, $m_2=0$ and both cross-covariance terms in $m_4$ vanish. The fourth-degree mean can still be nonzero if the marginal covariances do not commute.

The fourth-degree rotational mean also has a vector derivation. The vector triple-product identity reduces the nested bracket to
\begin{equation}
 Z_4=\tfrac1{24}(X^\trans V)(X\times V).
\end{equation}
Define the $3\times3$ matrix
\begin{equation}
 \mathcal W=\E[(X^\trans V)XV^\trans].
\end{equation}
Pairing the four Gaussian factors gives
\begin{equation}
 \mathcal W=(\tr C)C+\Sigma_X\Sigma_V+C^2.
\end{equation}
For any vectors $x,v$, the matrix $vx^\trans-xv^\trans$ is the skew matrix of $x\times v$. Consequently $m_4=\vex(\mathcal W^\trans-\mathcal W)/24$, which is exactly \eqref{eq:so3m4}.

For a compact covariance evaluation, define $\mathcal K_{ab}=\E[ab^\trans]$ for $a,b\in\{X,V\}$ and
\begin{equation}
 \mathcal I(a,b;p,q)=\tr(\mathcal K_{ab})\mathcal K_{pq}
                   +\mathcal K_{pa}\mathcal K_{qb}^\trans+\mathcal K_{pb}\mathcal K_{qa}^\trans.\label{eq:I}
\end{equation}
For $a,b,p,q\in\{X,V\}$, $\mathcal I(a,b;p,q)=\E[(a^\trans b)pq^\trans]\in\R^{3\times3}$. Set
\begin{align}
 G_{\rm rot}={}&\mathcal I(X,V;X,X)+\mathcal I(X,V;X,V)\nonumber\\
 &+\mathcal I(X,V;V,X)+\mathcal I(X,V;V,V)\nonumber\\
 &-\mathcal I(X,X;X,V)-\mathcal I(X,X;V,V)\nonumber\\
 &-\mathcal I(V,V;X,X)-\mathcal I(V,V;V,X).
\end{align}
Then $A+A^\trans=(G_{\rm rot}+G_{\rm rot}^\trans)/12$, and
\begin{align}
 T_B={}&\bigl(\tr\Sigma_X\tr\Sigma_V-\tr(\Sigma_X\Sigma_V)\bigr)I\nonumber\\
 &-(\tr\Sigma_V)\Sigma_X-(\tr\Sigma_X)\Sigma_V
              +\Sigma_X\Sigma_V+\Sigma_V\Sigma_X,\\
 T_C={}&\bigl(\tr(CC^\trans)-(\tr C)^2\bigr)I
             -CC^\trans-C^\trans C\nonumber\\
 &+(\tr C)(C+C^\trans),\\
 B={}&\tfrac14\bigl(4m_2m_2^\trans+T_B+T_C\bigr).\label{eq:so3B}
\end{align}
The $3\times3$ auxiliary matrices $T_B,T_C$ collect marginal- and cross-covariance terms in $B$. Combining these expressions with \eqref{eq:c4} gives the specialized centered covariance. They follow by expanding cross products and applying \eqref{eq:wick}; the structure-constant formula provides an alternative algebraic expression for this specialization.

\subsection{An Isotropic Correlated Rotation Example}\label{sec:isotropic}
Let $\Sigma_X=aI$, $\Sigma_V=bI$, and $C=cI$ on $\SO(3)$, where $a,b\ge0$ and $c^2\le ab$. The admissibility condition follows from the positive semidefiniteness of each corresponding $2\times2$ coordinate block. Equations~\eqref{eq:so3m2}--\eqref{eq:so3m4} give $m_2=m_4=0$, while
\begin{equation}
 C_2=(a+b+2c)I,\qquad C_4=-\tfrac16(ab-c^2)I.\label{eq:isotropic}
\end{equation}
Thus correlation affects the leading covariance and the magnitude of the fourth-order correction even when the mean coefficients vanish.

The vector triple-product identity gives
\begin{equation}
 Z_3=\tfrac1{12}\left[(X+V)(X^\trans V)-V\norm X^2-X\norm V^2\right].
\end{equation}
Isserlis' identity yields
\begin{equation}
 \E[Z_1Z_3^\trans]=-\tfrac13(ab-c^2)I,
 \qquad \E[Z_2Z_2^\trans]=\tfrac12(ab-c^2)I.
\end{equation}
Combining them gives \eqref{eq:isotropic}. For $a,b>0$, writing $c=\rho\sqrt{ab}$ with scalar correlation coefficient $\rho\in[-1,1]$ shows that $C_4=-ab(1-\rho^2)I/6$. The correction vanishes for $|\rho|=1$, when the two Gaussian vectors are almost surely collinear and their samplewise bracket vanishes. In particular, $a=b$ and $c=-a$ produces exact cancellation. These degenerate endpoints are admitted by the positive semidefinite input model.

For independent isotropic rotations, $C_4=-abI/6$: the first correction reduces the leading covariance.

\subsection{Translation--Rotation Structure on \texorpdfstring{$\SE(3)$}{SE(3)}}
Partition the transported cross-covariance according to the fixed ordering:
\begin{equation}
 C=\begin{bmatrix}
 C_{\rho\rho}&C_{\rho\phi}\\C_{\phi\rho}&C_{\phi\phi}
 \end{bmatrix}.
\end{equation}
Each block is $3\times3$: for example $C_{\phi\rho}=\E[\phi_X\rho_V^\trans]$ and $C_{\rho\phi}=\E[\rho_X\phi_V^\trans]$. The leading mean has the explicit block form
\begin{align}
 (m_2)_\rho={}&\tfrac12\vex(C_{\phi\rho}^\trans-C_{\phi\rho})
             +\tfrac12\vex(C_{\rho\phi}^\trans-C_{\rho\phi}),\\
 (m_2)_\phi={}&\tfrac12\vex(C_{\phi\phi}^\trans-C_{\phi\phi}).
\end{align}
The first equation comes from the two translational cross products in \eqref{eq:se3bracket}. It shows that translation--rotation dependence can generate a translational log mean. The second equation is the rotational result applied to the rotational cross block. There is no corresponding leading mean from $C_{\rho\rho}$ alone because pure translations commute.

The fourth-degree mean and covariance follow from the structure-constant contractions and contain interactions between marginal translation and rotation uncertainty and cross-covariance.

\subsection{A Valid Covariance for the Gaussian Comparison}\label{sec:psd}
For singular $C_2$, the truncation $\epsilon^2C_2+\epsilon^4C_4$ need not be positive semidefinite. The following covariance completion has the required fourth-degree coefficients and defines a valid Gaussian comparison.

\begin{proposition}[Covariance completion]\label{prop:psdcompletion}
The auxiliary polynomial vector
\begin{equation}
 Y_\epsilon=\epsilon Z_1+\epsilon^2Z_2+\epsilon^3Z_3+\epsilon^4m_4
\end{equation}
has mean $\epsilon^2m_2+\epsilon^4m_4$ and covariance
\begin{equation}
 \Cov(Y_\epsilon)=\epsilon^2C_2+\epsilon^4C_4
                  +\epsilon^6\E[Z_3Z_3^\trans]\succeq0.
 \label{eq:psdcompletion}
\end{equation}
\end{proposition}
\begin{proof}
Odd Gaussian means and the products of $Z_1,Z_2$ and of $Z_2,Z_3$ vanish by parity. Expanding the covariance gives \eqref{eq:psdcompletion}; positive semidefiniteness follows because this is an actual polynomial covariance.
\end{proof}
The sixth-degree term ensures positive semidefiniteness. The full sixth-degree pose covariance would also contain higher BCH coefficients.

\subsection{A Singular Covariance Example}
A singular joint covariance can make the fourth-degree truncation indefinite at every nonzero scale, even though its asymptotic coefficients are correct. On $\SO(3)$, let $U\sim\mathcal N(0,1)$, $X=Ue_1$ and $V=2Ue_2$, with $e_i$ the standard rotational coordinate directions. Direct BCH evaluation gives
\begin{equation}
 \begin{aligned}
 Z_1&=U(e_1+2e_2),\qquad Z_2=U^2e_3,\\
 Z_3&=-U^3e_1/3-U^3e_2/6.
 \end{aligned}
\end{equation}
Since $\E U^2=1$ and $\E U^4=3$,
\begin{equation}
 C_2=\begin{bmatrix}1&2&0\\2&4&0\\0&0&0\end{bmatrix},\qquad
 C_4=\begin{bmatrix}-2&-5/2&0\\-5/2&-2&0\\0&0&2\end{bmatrix}.
\end{equation}
The determinant of the leading $2\times2$ block of $\epsilon^2C_2+\epsilon^4C_4$ is $-9\epsilon^8/4$. Thus a negative eigenvalue exists for every $\epsilon>0$; its small-scale order is $\epsilon^6$, consistent with the omitted covariance remainder.

If $C_2\succ0$, a sufficient condition for a positive definite truncation is
\begin{equation}
 \epsilon^2\|C_4\|_2<\lambda_{\min}(C_2),
\end{equation}
where $\|\cdot\|_2$ is the operator norm, $\lambda_{\min}$ the smallest eigenvalue, and $\succ0$ means positive definite. Proposition~\ref{prop:psdcompletion} also covers singular $C_2$, including the example above.

\subsection{Relative Pose}\label{sec:relativepose}
The relative-pose operation~\cite{mangelson2020characterizing} reduces to the composition model by an exact linear coordinate conversion. For the left input model \eqref{eq:input}, set $\mathsf B=\Ad_{\bar T_1^{-1}}$. Direct multiplication gives
\begin{equation}
 T_1^{-1}T_2
 =\exp(\epsilon\widehat U)\exp(\epsilon\widehat W)
                 (\bar T_1^{-1}\bar T_2),
\end{equation}
where $U=-\mathsf B X$ and $W=\mathsf B Y$. Their covariance blocks are
\begin{equation}
 \begin{aligned}
 \Sigma_U&=\mathsf B\Sigma_X\mathsf B^\trans,&
 \Sigma_W&=\mathsf B\Sigma_Y\mathsf B^\trans,\\
 C_{UW}&=-\mathsf B\Sigma_{XY}\mathsf B^\trans.
 \end{aligned}
\end{equation}
Apply the two-input formulas with $C_{UW}=\E[UW^\trans]$.

The reduction follows from
\begin{equation}
 (\exp(\epsilon\widehat X)\bar T_1)^{-1}
   =\bar T_1^{-1}\exp(-\epsilon\widehat X)
\end{equation}
and conjugation of both exponentials by $\bar T_1^{-1}$.

If $X=Y$ almost surely, then $U=-W$ and the two exponentials cancel for every realization. Thus a shared uncertain world placement produces no relative-pose error in this model.
\subsection{Recentering}\label{sec:recenter}
Let $\mu_\epsilon=\epsilon^2m_2+\epsilon^4m_4$, and shift the nominal to $\bar T_\mu=\exp(\widehat\mu_\epsilon)\bar T$. The new left perturbation is
\begin{equation}
 \widetilde Z_\epsilon=\log\!\left(\exp(\widehat Z_\epsilon)\exp(-\widehat\mu_\epsilon)\right)^\vee.
\end{equation}
Locally this is $\operatorname{BCH}(Z_\epsilon,-\mu_\epsilon)$. For actual moment statements, the shifted logarithm must satisfy the same localization and uniform moment conditions; the bounds for the robotic motion groups continue to hold after this deterministic small shift. Define the vector
\begin{equation}
 h=\E[Z_1,[Z_1,m_2]],\qquad
 h^k=c_{ar}^{\ k}c_{bc}^{\ r}(C_2)_{ab}m_2^c.\label{eq:h}
\end{equation}
\begin{proposition}[Shifted moments]\label{prop:recenter}
In the new coordinates,
\begin{align}
 \E\widetilde Z_\epsilon&=-\tfrac{\epsilon^4}{12}h+O(\epsilon^6),\label{eq:shiftmean}\\
 \Cov(\widetilde Z_\epsilon)&=\epsilon^2C_2+\epsilon^4\widetilde C_4+O(\epsilon^6),\\
 \widetilde C_4&=C_4+\tfrac12\bigl(\ad_{m_2}C_2+C_2\ad_{m_2}^\trans\bigr).\label{eq:shiftcov}
\end{align}
Alternatively the shift
\begin{equation}
 \nu_\epsilon=\epsilon^2m_2+\epsilon^4(m_4-h/12)\label{eq:zeroshift}
\end{equation}
produces a new log mean of $O(\epsilon^6)$ and the same fourth-order covariance \eqref{eq:shiftcov}.
\end{proposition}
Appendix~\ref{app:recenter} proves the result. Intrinsic mean constructions are discussed in~\cite{pennec2006intrinsic,pennec2012exponential}.

\section{Direct Nonlinear Observation Moments}\label{sec:surface}
Let $\psi:\R^n\to\R$ be a scalar map of log coordinates. Its derivatives at the nominal coordinate are
\begin{equation}
 \begin{aligned}
 r_0&=\psi(0),&g_a&=\partial_a\psi(0),\\
 H_{ab}&=\partial_{ab}\psi(0),&K_{abc}&=\partial_{abc}\psi(0),\\
 \Phi_{abcd}&=\partial_{abcd}\psi(0).
 \end{aligned}\label{eq:derivatives}
\end{equation}
Indices range from $1$ to $n$. The gradient $g$ is a column vector; $H,K,\Phi$ are symmetric derivative tensors. They differentiate the complete observation map, including any pose action on geometry.

\begin{assumption}[Actual observation]\label{ass:observation}
The observation $r_\epsilon$ is measurable, agrees locally with $\psi(Z_\epsilon)$, and satisfies
\begin{equation}
 \psi\in C^6\text{ near }0,\qquad
 \sup_{0<\epsilon\le\epsilon_0}\E|r_\epsilon|^4<\infty.
 \label{eq:observationbound}
\end{equation}
\end{assumption}
Compactly supported localizations always provide one such observation. Section~\ref{sec:geometry} gives sufficient conditions for actual geometric residuals with noncompact support.

Substituting the BCH polynomial into the Taylor series gives $r_\epsilon=r_0+\sum_{j=1}^4\epsilon^jr_j+\cdots$, where
\begin{align}
 r_1={}&g_aZ_1^a,\nonumber\\
 r_2={}&g_aZ_2^a+\tfrac12H_{ab}Z_1^aZ_1^b,\nonumber\\
 r_3={}&g_aZ_3^a+H_{ab}Z_1^aZ_2^b
               +\tfrac16K_{abc}Z_1^aZ_1^bZ_1^c,\nonumber\\
 r_4={}&g_aZ_4^a+H_{ab}\left(Z_1^aZ_3^b+\tfrac12Z_2^aZ_2^b\right)\nonumber\\
       &+\tfrac12K_{abc}Z_1^aZ_1^bZ_2^c
               +\tfrac1{24}\Phi_{abcd}Z_1^aZ_1^bZ_1^cZ_1^d.
 \label{eq:rcoeff}
\end{align}
Each $r_j$ is homogeneous of degree $j$ in the original Gaussian vector; its Taylor factorial is already included.

\begin{theorem}[Scalar mean and variance]\label{thm:surface}
Under the joint Gaussian model and Assumptions~\ref{ass:pose}--\ref{ass:observation},
\begin{align}
 \E r_\epsilon&=r_0+\epsilon^2\mu_2+\epsilon^4\mu_4+O(\epsilon^6),\label{eq:rmean}\\
 \operatorname{Var}(r_\epsilon)&=\epsilon^2v_2+\epsilon^4v_4+O(\epsilon^6),\label{eq:rvar}
\end{align}
with
\begin{align}
 \mu_2={}&g_am_2^a+\tfrac12H_{ab}(C_2)_{ab},\label{eq:mu2}\\
 \mu_4={}&g_am_4^a+H_{ab}A_{ab}+\tfrac12H_{ab}B_{ab}
                  +\tfrac12K_{abc}D_{abc}\nonumber\\
         &+\tfrac1{24}\Phi_{abcd}P_{abcd},\label{eq:mu4}\\
 v_2={}&g_ag_b(C_2)_{ab},\label{eq:v2}\\
 v_4={}&2\chi_{13}+\chi_{22}-\mu_2^2,\label{eq:v4}\\
 \chi_{13}={}&g_ag_bA_{ab}+g_aH_{bc}D_{abc}
                    +\tfrac16g_aK_{bcd}P_{abcd},\label{eq:chi13}\\
 \chi_{22}={}&g_ag_bB_{ab}+g_aH_{bc}D_{bca}
                    +\tfrac14H_{ab}H_{cd}P_{abcd}.\label{eq:chi22}
\end{align}
All expectations are evaluated from the original Gaussian input using \eqref{eq:contractions}.
\end{theorem}
\begin{proof}
Parity gives $\E r_1=\E r_3=0$, so $\mu_2=\E r_2$ and $\mu_4=\E r_4$. Substituting \eqref{eq:rcoeff} proves the mean formulas. For variance, center before multiplying:
\begin{equation}
 r_\epsilon-\E r_\epsilon
 =\epsilon r_1+\epsilon^2(r_2-\mu_2)+\epsilon^3r_3+\cdots.
\end{equation}
Through degree four, the nonzero expectations in its square are
\begin{equation}
 \epsilon^2\E r_1^2+
 \epsilon^4\left(2\E[r_1r_3]+\E r_2^2-\mu_2^2\right).
\end{equation}
Thus $\chi_{13}=\E[r_1r_3]$ and $\chi_{22}=\E r_2^2$, yielding \eqref{eq:chi13}--\eqref{eq:chi22}. Apply Lemma~\ref{lem:localization} to the smooth local map of $\epsilon w$ defining the actual observation, with $p=4$ and raw orders one and two, to justify the $O(\epsilon^6)$ remainders.
\end{proof}
The fourth-degree mean uses $r_4$, whereas the variance uses $r_1,r_2,r_3$.

If $\psi$ is linear in log coordinates, the result reduces to $\mu_j=g^\trans m_j$ and $v_j=g^\trans C_jg$.

\section{Gaussian Closure and Observation-Moment Preservation}\label{sec:closurediagnostic}
Consider a Gaussian approximation of the composed logarithm with the same mean and covariance coefficients through fourth degree. Its third central moment vanishes.

\subsection{The Leading Third Central Moment}
Define the fully symmetric tensor
\begin{align}
 \mathcal T_{abc}={}&D_{abc}+D_{acb}+D_{bca}\nonumber\\
 &-m_2^a(C_2)_{bc}-m_2^b(C_2)_{ac}-m_2^c(C_2)_{ab}.
 \label{eq:thirdcentral}
\end{align}
\begin{proposition}[Third-moment coefficient]\label{prop:thirdcentral}
Under the joint input model and Assumption~\ref{ass:pose},
\begin{equation}
 \E\!\left[(Z_\epsilon-\E Z_\epsilon)^a
           (Z_\epsilon-\E Z_\epsilon)^b
           (Z_\epsilon-\E Z_\epsilon)^c\right]
 =\epsilon^4\mathcal T_{abc}+O(\epsilon^6).
 \label{eq:thirdmoment}
\end{equation}
Let $Q^c\in\R^{2n\times2n}$ denote the symmetric slice with entries $Q^c_{pq}$ for fixed output component $c$, and set $N^c=LSQ^cSL^\trans\in\R^{n\times n}$. Tensor $\mathcal T\in\R^{n\times n\times n}$ has one coordinate unit per index. Then
\begin{equation}
 \mathcal T_{abc}
 =2\left(N^c_{ab}+N^b_{ac}+N^a_{bc}\right).
 \label{eq:thirdcompact}
\end{equation}
Thus $\mathcal T$ is computable from the joint covariance and the linear and quadratic BCH coefficients.
\end{proposition}
\begin{proof}
The degree-three product of $Z_1$ has zero expectation. At degree four, the quadratic coefficient occupies one of three factors, giving $D_{abc}+D_{acb}+D_{bca}$. Centering subtracts the three products of $m_2$ and $C_2$ in \eqref{eq:thirdcentral}; the mean-cubed term begins at degree six. Degree-five expectations vanish by Gaussian parity. The localization argument applies to cubic products using the sixth-moment bound. Finally, Wick pairing gives
\begin{equation}
 D_{abc}=(C_2)_{ab}m_2^c+2(LSQ^cSL^\trans)_{ab},
 \label{eq:Dcompact}
\end{equation}
which proves \eqref{eq:thirdcompact}.
\end{proof}
Symmetric cross-covariance implies $m_2=0$, but does not imply $\mathcal T=0$.

\subsection{An Explicit Gaussian-Closure Gap}
Let $Z_\epsilon^{\rm G}\in\R^n$ be Gaussian with
\begin{align}
 \E Z_\epsilon^{\rm G}
   &=\epsilon^2m_2+\epsilon^4m_4+O(\epsilon^6),\nonumber\\
 \Cov(Z_\epsilon^{\rm G})
   &=\epsilon^2C_2+\epsilon^4C_4+O(\epsilon^6).
 \label{eq:gaussianmatch}
\end{align}
Proposition~\ref{prop:psdcompletion} supplies one such covariance, including when $C_2$ is singular.

\begin{theorem}[Main result: effect of Gaussian replacement]\label{thm:closure}
Assume the joint Gaussian pose model, Assumption~\ref{ass:pose}, and \eqref{eq:gaussianmatch}. Let the actual observation families $r_\epsilon$ and $r_\epsilon^{\rm G}$ agree locally with the same scalar $C^6$ map $\psi$, evaluated on their respective logarithmic coordinates. Assume both have uniformly bounded fourth moments. Then
\begin{align}
 \E r_\epsilon-\E r_\epsilon^{\rm G}
 &=\tfrac{\epsilon^4}{6}K_{abc}\mathcal T_{abc}
   +O(\epsilon^6),\label{eq:closuremean}\\
 \operatorname{Var}(r_\epsilon)
 -\operatorname{Var}(r_\epsilon^{\rm G})
 &=\epsilon^4g_aH_{bc}\mathcal T_{abc}
   +O(\epsilon^6).\label{eq:closurevar}
\end{align}
The result also holds for smooth compactly supported localizations of $\psi$.
\end{theorem}
\begin{proof}
The two log means and raw second moments agree through degree four. The leading raw fourth moment is $\epsilon^4P$, since $Z_1$ is Gaussian; both families share this coefficient. Their raw third moments differ by $\epsilon^4\mathcal T+O(\epsilon^6)$, because the mean--covariance products agree and a Gaussian has zero third central moment.

Taylor-expand $\psi$ through degree five. The third-derivative term gives \eqref{eq:closuremean}. The corresponding expansion of $\psi^2$, followed by subtraction of the squared means, leaves the third-moment term $g_aH_{bc}\mathcal T_{abc}$ in the variance. Equivalently, it is the twice-counted product of the linear and quadratic observation terms; its factor two cancels the quadratic Taylor factor $1/2$.

For the actual family, the raw moments through degree five follow by cutoff localization and Gaussian parity. The sixth-moment bound controls tails of products of degrees at most five by H\"older's inequality. For the Gaussian family, its mean is $O(\epsilon^2)$ and covariance is $O(\epsilon^2)$. A raw fifth moment is $O(\epsilon^6)$: its lowest-degree nonzero Gaussian pairing contains one mean and two covariance factors. Its sixth absolute moment is $O(\epsilon^6)$. Gaussian tails outside a fixed neighborhood are exponentially small, including for singular covariances. Local Taylor remainders and the assumed observation moment bounds therefore give $O(\epsilon^6)$ errors without requiring a smooth covariance square root.
\end{proof}

For a fixed observation, the fourth-degree mean and variance gaps vanish when $K_{abc}\mathcal T_{abc}=0$ and $g_aH_{bc}\mathcal T_{abc}=0$, respectively.

\subsection{Statistics Needed for Observation Moments}
\begin{corollary}[Preservation for every scalar observation]\label{cor:sufficiency}
Under the hypotheses of Theorem~\ref{thm:closure}, the tuple
\begin{equation}
 (m_2,m_4,C_2,C_4,\mathcal T)
 \label{eq:momentinterface}
\end{equation}
determines the mean and variance through fourth degree for every admissible smooth scalar observation. A Gaussian family satisfying \eqref{eq:gaussianmatch} agrees with the actual family to this order for every such observation if and only if $\mathcal T=0$.
\end{corollary}
\begin{proof}
The tuple determines raw moments of degrees one and two through fourth order. It determines the degree-four coefficient of the raw third moment by adding the three mean--covariance products to $\mathcal T$. The leading raw fourth moment is fixed by $C_2$:
\begin{equation}
 P_{abcd}=(C_2)_{ab}(C_2)_{cd}
 +(C_2)_{ac}(C_2)_{bd}+(C_2)_{ad}(C_2)_{bc}.
 \label{eq:pointP}
\end{equation}
These are all the raw-moment coefficients needed for the observation's mean and variance through degree four. If $\mathcal T=0$, Theorem~\ref{thm:closure} gives agreement. Conversely, choose a smooth cutoff that equals one near zero and multiply it by the cubic polynomial $\mathcal T_{abc}z^az^bz^c/6$. Its third derivative at zero is $\mathcal T$, so its mean gap has coefficient $\sum_{abc}\mathcal T_{abc}^2/6$. Agreement for every admissible observation therefore forces $\mathcal T=0$.
\end{proof}
For an explicit calculation, write the Gaussian observation coefficients as $\mu_4^{\rm G}$ and $v_4^{\rm G}$. They are
\begin{align}
 \mu_4^{\rm G}={}&g_am_4^a
 +\tfrac12H_{ab}\bigl((C_4)_{ab}+m_2^am_2^b\bigr)\nonumber\\
 &+\tfrac12K_{abc}m_2^a(C_2)_{bc}
 +\tfrac1{24}\Phi_{abcd}P_{abcd},\label{eq:gaussianmu4}\\
 v_4^{\rm G}={}&g_a(C_4)_{ab}g_b
 +2g_a(C_2)_{ab}H_{bc}m_2^c\nonumber\\
 &+\tfrac12\tr(HC_2HC_2)
 +g_aK_{bcd}(C_2)_{ab}(C_2)_{cd}.\label{eq:gaussianv4}
\end{align}
The second-degree coefficients are the same $\mu_2,v_2$ as in Theorem~\ref{thm:surface}. The full fourth-degree coefficients are recovered by
\begin{align}
 \mu_4&=\mu_4^{\rm G}+\tfrac16K_{abc}\mathcal T_{abc},
 \label{eq:correctedmu4}\\
 v_4&=v_4^{\rm G}+g_aH_{bc}\mathcal T_{abc}.
 \label{eq:correctedv4}
\end{align}
Substitution of \eqref{eq:thirdcentral} and \eqref{eq:pointP} into the direct formulas gives these corrections. For $n=6$, the symmetric tensor $\mathcal T$ has at most 56 distinct entries.

\subsection{Vector Observations and Cross-Covariances}\label{sec:vector}
The scalar theorem extends to vector observations by polarization.

\begin{corollary}[Vector observations]\label{cor:vector}
Let $\Psi=(\psi_1,\ldots,\psi_m):\R^n\to\R^m$ be locally $C^6$, where $m$ is the output dimension. Suppose each actual component and its Gaussian comparison satisfy the observation hypotheses of Theorem~\ref{thm:closure}. Let $R_\epsilon$ and $R_\epsilon^{\rm G}$ be the corresponding random vectors. For component $i$, set
\begin{equation}
 g_a^{(i)}=\partial_a\psi_i(0),\quad
 H_{ab}^{(i)}=\partial_{ab}\psi_i(0),\quad
 K_{abc}^{(i)}=\partial_{abc}\psi_i(0).
\end{equation}
With output indices $i,j\in\{1,\ldots,m\}$ and algebra indices $a,b,c\in\{1,\ldots,n\}$,
\begin{align}
 \E R_\epsilon^i-\E(R_\epsilon^{\rm G})^i
 &=\tfrac{\epsilon^4}{6}K_{abc}^{(i)}\mathcal T_{abc}
       +O(\epsilon^6),\\
 \Cov(R_\epsilon)_{ij}-\Cov(R_\epsilon^{\rm G})_{ij}
 &=\tfrac{\epsilon^4}{2}
   \bigl(g_a^{(i)}H_{bc}^{(j)}+g_a^{(j)}H_{bc}^{(i)}\bigr)
       \mathcal T_{abc}\nonumber\\
 &\quad+O(\epsilon^6).
 \label{eq:vectorgap}
\end{align}
The tuple in \eqref{eq:momentinterface} therefore determines vector means and all cross-covariances through fourth degree.
\end{corollary}
\begin{proof}
Apply Theorem~\ref{thm:closure} to each $\psi_i$ for the means. For arbitrary scalar random variables $A,B$, use
\begin{equation}
 \Cov(A,B)=\tfrac12\bigl(\operatorname{Var}(A+B)
                    -\operatorname{Var}(A)-\operatorname{Var}(B)\bigr).
\end{equation}
The scalar map $\psi_i+\psi_j$ has derivatives $g^{(i)}+g^{(j)}$ and $H^{(i)}+H^{(j)}$. Subtracting the two individual variance gaps leaves \eqref{eq:vectorgap}. The component fourth-moment bounds imply the same bound for their sum. Sufficiency follows by applying the scalar interface to components and sums.
\end{proof}

\subsection{Dependence on the Observation}\label{sec:observationclasses}
For a fixed observation $\psi$, the closure errors depend only on $K:\mathcal T$ and $g_aH_{bc}\mathcal T_{abc}$. These contractions can vanish even when $\mathcal T\ne0$.

Table~\ref{tab:observationclasses} gives local polynomial cases. The maps may be multiplied by a smooth cutoff equal to one near zero, making them admissible on a general group without changing any displayed derivative or gap coefficient.
\begin{table}[t]
\centering\small
\caption{Fourth-degree Gaussian-closure losses for local log-coordinate observations. $d$ is a deterministic offset; the entries are coefficients before multiplication by $\epsilon^4$.}
\label{tab:observationclasses}
\begin{tabular}{>{\raggedright\arraybackslash}p{.31\columnwidth}>{\raggedright\arraybackslash}p{.23\columnwidth}>{\raggedright\arraybackslash}p{.29\columnwidth}}
\toprule Local observation & Mean loss & Variance loss\\\midrule
$d+g^\trans z$ & $0$ & $0$\\
$d+\tfrac12z^\trans Hz$ & $0$ & $0$\\
$d+g^\trans z+\tfrac12z^\trans Hz$ & $0$ & $g_aH_{bc}\mathcal T_{abc}$\\
$d+\tfrac16K_{abc}z^az^bz^c$ & $K:\mathcal T/6$ & $0$\\\bottomrule
\end{tabular}
\end{table}

For a purely quadratic local map, $g=K=0$ and variance can first appear at fourth degree. Both routes give
\begin{equation}
 v_4=\tfrac12\tr(HC_2HC_2).
\end{equation}
First-order propagation misses this leading variance, whereas fourth-degree Gaussian closure preserves it.

For a cubic map, closure can alter the mean at fourth degree while the variance first appears at degree six.
\subsection{Deriving the Correction from Raw Moments}\label{sec:closurerawmoments}
The correction follows from the first four raw logarithmic moments. Define
\begin{equation}
 U_{abc}=\mathcal T_{abc}
 +m_2^a(C_2)_{bc}+m_2^b(C_2)_{ac}+m_2^c(C_2)_{ab}.
 \label{eq:rawthirdcoefficient}
\end{equation}
The symmetric array $U_{abc}$ is the degree-four raw third-moment coefficient. The actual first four raw moments, to the required degrees, are
\begin{align}
 \E Z_\epsilon^a={}&\epsilon^2m_2^a+\epsilon^4m_4^a+O(\epsilon^6),\\
 \E[Z_\epsilon^aZ_\epsilon^b]={}&\epsilon^2(C_2)_{ab}
 +\epsilon^4\bigl((C_4)_{ab}+m_2^am_2^b\bigr)+O(\epsilon^6),\\
 \E[Z_\epsilon^aZ_\epsilon^bZ_\epsilon^c]={}&\epsilon^4U_{abc}+O(\epsilon^6),\\
 \E[Z_\epsilon^aZ_\epsilon^bZ_\epsilon^cZ_\epsilon^d]
 ={}&\epsilon^4P_{abcd}+O(\epsilon^6).
 \label{eq:rawmoment-list}
\end{align}
A moment-matched Gaussian has the same first, second, and fourth lines. Its raw third moment lacks $\mathcal T$ and contains only the mean--covariance products.

For the mean, substitute \eqref{eq:rawmoment-list} into
\begin{align}
 \E\psi(Z_\epsilon)={}&r_0+g_a\E Z_\epsilon^a
 +\tfrac12H_{ab}\E[Z_\epsilon^aZ_\epsilon^b]\nonumber\\
 &+\tfrac16K_{abc}\E[Z_\epsilon^aZ_\epsilon^bZ_\epsilon^c]\nonumber\\
 &+\tfrac1{24}\Phi_{abcd}
       \E[Z_\epsilon^aZ_\epsilon^bZ_\epsilon^cZ_\epsilon^d]+O(\epsilon^6).
\end{align}
Symmetry of $K$ makes the three mean--covariance contractions equal. Their combined coefficient is $1/2$, giving \eqref{eq:gaussianmu4}; the remaining contraction is $K:\mathcal T/6$.

For variance, it is convenient to write the Gaussian variable as its mean plus a centered Gaussian $\zeta$. To the needed order, its covariance is $\epsilon^2C_2+\epsilon^4C_4$. Expanding about the mean changes the observation gradient from $g$ to $g+\epsilon^2Hm_2+O(\epsilon^4)$. Consequently the linear contribution to variance is
\begin{align}
 &\epsilon^2g^\trans C_2g\nonumber\\
 &\quad+\epsilon^4\left(g^\trans C_4g+2g^\trans C_2Hm_2\right)
 +O(\epsilon^6).
\end{align}
The centered quadratic response contributes
\begin{equation}
 \tfrac12\epsilon^4\tr(HC_2HC_2)
\end{equation}
to the variance.
Twice the covariance of the linear and cubic responses contributes
\[
 \epsilon^4g_aK_{bcd}(C_2)_{ab}(C_2)_{cd}.
\]
These factors can be verified directly from Wick pairing.

Put
\[
 Q_H=\zeta^\trans H\zeta/2,\qquad
 L_g=g^\trans\zeta,\qquad
 C_K=K_{abc}\zeta^a\zeta^b\zeta^c/6.
\]
Then
\begin{align}
 \operatorname{Var}(Q_H)&=\tfrac{\epsilon^4}{2}\tr(HC_2HC_2)+O(\epsilon^6),\\
 2\Cov(L_g,C_K)&=\tfrac{\epsilon^4}{3}g_aK_{bcd}P_{abcd}+O(\epsilon^6)\nonumber\\
 &=\epsilon^4g_aK_{bcd}(C_2)_{ab}(C_2)_{cd}+O(\epsilon^6).
\end{align}
The quadratic variance subtracts the squared quadratic mean, leaving two of the three Wick pairings. The linear--cubic expression has three equal pairings because $K$ is symmetric, cancelling its factor $1/3$. These are all terms in \eqref{eq:gaussianv4}. For the actual non-Gaussian logarithm, twice the linear--quadratic covariance additionally contains $\epsilon^4g_aH_{bc}\mathcal T_{abc}$.

\subsection{Example with Vanishing Mean Coefficients}\label{sec:closuretoy}
Consider $\SO(3)$ with $X=Ue_1$, $V=We_2$, where $U$ and $W$ are independent centered Gaussians with variances $a$ and $b$. Then
\begin{equation}
 Z_1=(U,W,0)^\trans,\qquad
 Z_2=(0,0,UW/2)^\trans.
\end{equation}
Here $m_2=m_4=0$, but
\begin{equation}
 \mathcal T_{123}=\tfrac12\E[U^2W^2]=\tfrac12ab,
\end{equation}
with the same value for all six permutations of $(1,2,3)$. Thus zero mean coefficients do not imply vanishing third central moment.

Take the smooth log-coordinate observation $\psi(z)=z^1z^2z^3$. Its leading mean is $\epsilon^4ab/2+O(\epsilon^6)$. A centered Gaussian with the same covariance has zero cubic mean. The closure formula reproduces the difference because $K$ has six unit mixed entries, so $K:\mathcal T/6=ab/2$.

\section{Geometric Observations and Analytic Consequences}\label{sec:geometry}
\begin{table}[t]
\centering\small
\caption{Point, surface, and geodesic notation. Spatial derivatives and pose-coordinate derivatives are different.}
\label{tab:geometrynotation}
\begin{tabularx}{\columnwidth}{@{}>{\raggedright\arraybackslash}p{.27\columnwidth}>{\raggedright\arraybackslash}X@{}}
\toprule Symbol & Meaning and dimension\\\midrule
$p,\allowbreak\widetilde p,\allowbreak\operatorname{pos}$ & Tool point, homogeneous lift, and Cartesian selection.\\
$\bar q,\allowbreak q_\epsilon,\allowbreak\delta q_\epsilon$ & Nominal/actual point and error $q_\epsilon-\bar q$; $\R^3$.\\
$\varphi,f,\allowbreak\psi=\varphi\circ f$ & Spatial field and point action; $\psi=\varphi\circ f$.\\
$J_q$ & Point Jacobian $[I_3\;-\bar q^\wedge]$, $3\times6$.\\
$\varphi_j,\allowbreak\mathcal F_j$ & Spatial-field and point-map derivatives.\\
$F_k,\allowbreak q_k$ & Ordered-product and point coefficients; see \eqref{eq:orderedproductcoeff}.\\
$B_t,B_r$ & Translation/rotation RMS; raw second moments $B_t^2,B_r^2$.\\
$\varphi_{\rm plane},n,b$ & Plane field: unit normal $n$ and offset $b$.\\
$\varphi_{\rm sphere},c,R$ & Sphere field: center $c\in\R^3$, radius $R>0$.\\
$\varphi_{\rm wave},a,b,k$ & Wave amplitude, offset, frequency; the field is a vertical residual.\\
$\mathcal M,\allowbreak\sigma(u,v)$ & Fixed surface and wave chart; see \eqref{eq:wavechart}.\\
$\psi_{\rm geo},D_\epsilon$ & Geodesic observation and random distance.\\
$d_{\mathcal M},D_\epsilon$ & Intrinsic surface distance and its random observation; units of length.\\
$s(u),\allowbreak\eta_i,\allowbreak\Pi$ & Arc coordinate, endpoint chart map, and $2\times3$ horizontal selector.\\
$G^\oplus,Z_\epsilon^\oplus$ & Two-endpoint product group/log: dimensions $12$; input dimension $24$.\\
$J_i,J_\eta,\allowbreak\Omega$ & Endpoint Jacobians/covariance: $2\times6$, $4\times12$, $4\times4$.\\
\bottomrule
\end{tabularx}
\end{table}

\subsection{Point Action and Surface Fields}
For $G=\SE(3)$ and a deterministic tool-frame point $p\in\R^3$, write $\widetilde p=[p;1]$ and let $\operatorname{pos}$ select the first three homogeneous coordinates. Put
\begin{equation}
 \begin{aligned}
 \bar q&=\operatorname{pos}(\bar T\widetilde p),\\
 q_\epsilon&=\operatorname{pos}\!\left(
             \exp(\widehat Z_\epsilon)\bar T\widetilde p\right),\\
 r_\epsilon&=\varphi(q_\epsilon).
 \end{aligned}\label{eq:pointresidual}
\end{equation}
Then $\psi(z)=\varphi(f(z))$ with $f(z)=\operatorname{pos}(\exp(\widehat z)[\bar q;1])$. If $\varphi$ is $C^6$ near $\bar q$, globally measurable and of at most polynomial growth, Assumption~\ref{ass:observation} holds: bounded rotations and Gaussian translations give the required moment bound. The rotation-only $\SO(3)$ case follows by setting translations to zero and using the three rotation coordinates.

The observation gradient is
\begin{equation}
 g=J_q^\trans\nabla\varphi(\bar q),\qquad
 J_q=[I_3\;-\bar q^\wedge].\label{eq:pointjac}
\end{equation}
Appendix~\ref{app:derivatives} gives the derivatives of the composite map $\psi=\varphi\circ f$ through fourth order.

Three concrete fields are
\begin{align}
 \varphi_{\rm plane}(q)&=n^\trans q-b,\qquad\|n\|=1,\\
 \varphi_{\rm sphere}(q)&=\|q-c\|-R,\qquad R>0,\quad\bar q\ne c,\\
 \varphi_{\rm wave}(q)&=q_3-a\sin(kq_1)-b.\label{eq:wavefield}
\end{align}
Here $n$ is the unit surface normal; $c\in\R^3$ and $R$ are the sphere center and radius, and the local symbols $a,b,k$ are wave amplitude, offset and spatial angular frequency. The first two fields are exact signed distances. The wave field is a vertical discrepancy from the graph at the same horizontal coordinate. Since
\begin{equation}
 \|\nabla\varphi_{\rm wave}(q)\|^2
 =1+a^2k^2\cos^2(kq_1),
\end{equation}
the wave residual measures vertical discrepancy rather than signed Euclidean distance.

\subsection{Cartesian Point Expansion}\label{sec:cartesianroute}
A direct expansion of the ordered exponential product gives the same residual coefficients in Cartesian coordinates. Define
\begin{equation}
 F_k(\widehat X,\widehat V)
 =\sum_{i=0}^k\frac{\widehat X^i\widehat V^{k-i}}{i!(k-i)!}.
 \label{eq:orderedproductcoeff}
\end{equation}
Matrix-exponential multiplication gives
\begin{equation}
 q_\epsilon=\bar q+\sum_{k=1}^4\epsilon^k q_k+\cdots,
 \qquad q_k=\operatorname{pos}(F_k\bar T\widetilde p).
 \label{eq:cartesian-pointcoeff}
\end{equation}
For example,
\begin{align}
 F_1={}&\widehat X+\widehat V,\\
 F_2={}&\tfrac12\widehat X^2+\widehat X\widehat V+\tfrac12\widehat V^2,\\
 F_3={}&\tfrac16\widehat X^3+\tfrac12\widehat X^2\widehat V
             +\tfrac12\widehat X\widehat V^2+\tfrac16\widehat V^3.
\end{align}

Let $\varphi_j=D^j\varphi(\bar q)$ denote the spatial derivatives already defined above. Expanding $\varphi(q_\epsilon)$ gives the same scalar coefficients as \eqref{eq:rcoeff}:
\begin{align}
 r_1={}&\varphi_1[q_1],\\
 r_2={}&\varphi_1[q_2]+\tfrac12\varphi_2[q_1,q_1],\\
 r_3={}&\varphi_1[q_3]+\varphi_2[q_1,q_2]
                      +\tfrac16\varphi_3[q_1,q_1,q_1],\\
 r_4={}&\varphi_1[q_4]+\varphi_2[q_1,q_3]
                  +\tfrac12\varphi_2[q_2,q_2]\nonumber\\
 &+\tfrac12\varphi_3[q_1,q_1,q_2]
                  +\tfrac1{24}\varphi_4[q_1,q_1,q_1,q_1].
 \label{eq:spatial-residualcoeff}
\end{align}
The factor $1/2$ in the cubic-derivative part of $r_4$ is $3/6$: the degree-two point coefficient can occupy any of the three arguments. Similarly, the two placements of $q_1,q_3$ cancel the quadratic Taylor factor $1/2$. These combinatorial factors are included before Gaussian expectation is taken.

Equivalence follows from the local identity
$\exp(\widehat Z_\epsilon)=\exp(\epsilon\widehat X)\exp(\epsilon\widehat V)$.

\subsection{Mean and Variance Corrections}
For two arrays of the same order, a colon denotes full contraction: $H:C_2=\sum_{ab}H_{ab}(C_2)_{ab}$ and $K:\mathcal T=\sum_{abc}K_{abc}\mathcal T_{abc}$. The mean correction $\mu_2$ combines the log-mean drift $g^\trans m_2$ with curvature acting on leading uncertainty, $H:C_2/2$. Even if $m_2=0$, the observation mean can differ from its nominal value.

The fourth-degree variance contains $2\E[r_1r_3]$, $\E[r_2^2]$, and $-(\E r_2)^2$. The first term is an interaction between linear and cubic response. The last two form the variance of the quadratic response.

For the residual relative to its nominal value, put $\Delta r_\epsilon=r_\epsilon-r_0$. Then
\begin{equation}
 \E\Delta r_\epsilon=\epsilon^2\mu_2+\epsilon^4\mu_4+O(\epsilon^6),
 \qquad \operatorname{Var}(\Delta r_\epsilon)=\operatorname{Var}(r_\epsilon).
\end{equation}
A clearance decision uses the absolute mean $r_0+\E\Delta r_\epsilon$, which includes the nominal gap.

\subsection{The Wave Residual}\label{sec:waveinterpretation}
For $\varphi_{\rm wave}(q)=q_3-a\sin(kq_1)-b$, the actual observation is
\begin{equation}
 r_\epsilon=(q_\epsilon)_3-a\sin\bigl(k(q_\epsilon)_1\bigr)-b.
\end{equation}
The moments include vertical displacement, horizontal displacement along the wave, and their dependence. Field curvature can shift the residual mean even for centered horizontal perturbations.

For a point $q$ near a regular point $q_\star$ of an implicit surface, the local signed Euclidean distance, oriented by the field gradient, satisfies
\begin{equation}
 d_{\rm Euc}(q)
 =\frac{\varphi(q)}{\|\nabla\varphi(q_\star)\|}+O(\|q-q_\star\|^2),
 \quad \varphi(q_\star)=0,
 \label{eq:implicit-localdistance}
\end{equation}
where the distance is defined in a smooth tubular neighborhood and $q_\star$ is fixed.

\subsection{Point and Rotation RMS}\label{sec:pointrmsdetail}
For applications reporting tool-position error, let $\delta q_\epsilon=q_\epsilon-\bar q$. Define
\begin{equation}
 B_t^2=\E\|\delta q_\epsilon\|^2
      =\|\E\delta q_\epsilon\|^2+\tr\Cov(\delta q_\epsilon).
 \label{eq:point-rms-definition}
\end{equation}
It includes both mean error and random dispersion. If $S_2^q=\E[q_1q_1^\trans]$ and
\begin{equation}
 S_4^q=\E[q_1q_3^\trans+q_3q_1^\trans+q_2q_2^\trans],
\end{equation}
then
\begin{equation}
 B_t^2=\epsilon^2\tr S_2^q+\epsilon^4\tr S_4^q+O(\epsilon^6).
\end{equation}
Here $S_2^q,S_4^q$ are $3\times3$ raw-moment coefficient matrices, $\tr$ adds their three diagonal entries, and $B_t$ is the nonnegative translational RMS (in meters). In contrast, the fourth-order centered point covariance subtracts $\E q_2(\E q_2)^\trans$. For logarithmic rotation error $\phi_\epsilon$, the analogous quantity is $B_r^2=\E\|\phi_\epsilon\|^2$. Here $B_r$ is rotational RMS in radians, $\phi_\epsilon$ is the rotational block of $Z_\epsilon$, and $C_{j,\phi\phi}$ is the bottom-right $3\times3$ covariance block. Its fourth-degree term includes $\|(m_2)_\phi\|^2$ in addition to $\tr(C_{4,\phi\phi})$.

\subsection{A Point-to-Plane Counterexample to Gaussian Replacement}\label{sec:planeexample}
Let $e_1,e_2,e_3$ now denote the standard coordinate vectors of $\R^3$. On $\SO(3)$, take
\begin{equation}
 X=Ue_1,\quad V=We_2,\quad
 \Cov\begin{pmatrix}U\\W\end{pmatrix}
 =\begin{bmatrix}a&c\\c&b\end{bmatrix},
 \label{eq:planeinput}
\end{equation}
where $(U,W)$ is centered Gaussian, $a,b>0$ and $c^2<ab$. Rotate the nominal point $\bar q=\ell e_1$, $\ell>0$, and measure its signed distance to the plane $q_3=0$. Exact rotation multiplication gives
\begin{equation}
 r_\epsilon=-\ell\cos(\epsilon U)\sin(\epsilon W),\qquad
 \E r_\epsilon=0.
 \label{eq:exactplane}
\end{equation}
Using the joint Gaussian characteristic function,
\begin{align}
 \operatorname{Var}(r_\epsilon)=\tfrac{\ell^2}{4}\bigl[&1+e^{-2a\epsilon^2}-e^{-2b\epsilon^2}\nonumber\\
 &-e^{-2(a+b)\epsilon^2}\cosh(4c\epsilon^2)\bigr].
 \label{eq:exactplanevariance}
\end{align}
It follows that
\begin{equation}
 v_2=\ell^2b,\qquad
 v_4=-\ell^2(ab+b^2+2c^2).
 \label{eq:trueplanev4}
\end{equation}

Now replace the composed logarithm by any valid Gaussian satisfying \eqref{eq:gaussianmatch}. Its fourth-degree observation coefficient is
\begin{equation}
 v_4^{\rm G}=-\ell^2\left(\tfrac12ab+b^2+\tfrac32c^2\right),
\end{equation}
so
\begin{equation}
 v_4-v_4^{\rm G}=-\tfrac{\ell^2}{2}(ab+c^2).
 \label{eq:planegap}
\end{equation}
To verify the discrepancy using Theorem~\ref{thm:closure}, the relevant derivatives and tensor entries are
\begin{equation}
 \begin{gathered}
 g=(0,-\ell,0)^\trans,\qquad H_{13}=H_{31}=\ell/2,\\
 \mathcal T_{123}=(ab+c^2)/2,
 \end{gathered}
\end{equation}
with the same $\mathcal T$ value for all permutations of $(1,2,3)$ and no other nonzero Hessian entries. Thus $g_aH_{bc}\mathcal T_{abc}$ is exactly \eqref{eq:planegap}. Appendix~\ref{app:plane} derives the Gaussian coefficient independently from the pose moments.

\subsection{Correlation and Field Curvature Are Separate Effects}
For commuting translations $X=Ue$, $V=\pm Ue$, with $e$ a fixed unit translation direction and $U\sim\mathcal N(0,1)$, the composed coordinate is exactly $(1\pm1)\epsilon Ue$. Its variance along $e$ is $4\epsilon^2$ or zero. An independence model with the same marginals predicts $2\epsilon^2$ in either case.

Nonlinear residual effects can also arise when all brackets vanish. For a pure horizontal translation,
\begin{equation}
 q_\epsilon=(x_0+\epsilon U,y_0,z_0),\qquad U\sim\mathcal N(0,\tau^2),
\end{equation}
the wave residual has exact mean
\begin{equation}
 \E r_\epsilon=z_0-b-ae^{-k^2\tau^2\epsilon^2/2}\sin(kx_0).
 \label{eq:exactwavemean}
\end{equation}
Here $x_0,y_0,z_0$ are fixed Cartesian coordinates and $\tau^2$ is the horizontal variance. With $\theta=kx_0$, its local mean coefficients are
\begin{equation}
 \mu_2=\tfrac12ak^2\tau^2\sin\theta,\qquad
 \mu_4=-\tfrac18ak^4\tau^4\sin\theta.
\end{equation}
These mean corrections arise from field curvature.

\subsection{Two-Point Geodesic Distance on the Wave Surface}\label{sec:geodesic}
\begin{figure}[!htbp]
 \centering
 \includegraphics[width=\linewidth,height=0.28\textheight,keepaspectratio]{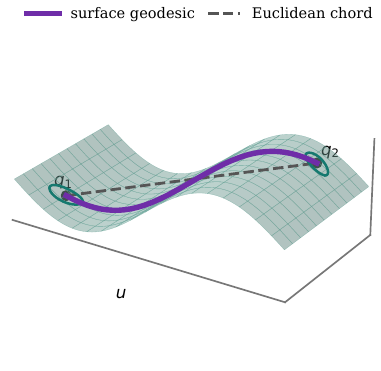}
 \caption{Intrinsic and ambient separation on a sinusoidal cylindrical surface. The solid curve is a minimizing surface path; the dashed chord is unconstrained. Green contours schematically indicate endpoint variation.}
 \label{fig:wavegeodesic}
\end{figure}

Consider the intrinsic distance between two uncertain points on a fixed surface. This measures separation along the surface, in contrast to a point-to-surface residual. Figure~\ref{fig:wavegeodesic} shows the geometry.

For a connected smooth embedded surface $\mathcal M\subset\R^3$ with its induced Euclidean metric, define
\begin{equation}
 d_{\mathcal M}(q_1,q_2)=\inf_\gamma\int_0^1\|\dot\gamma(t)\|\,dt,
 \label{eq:geodesicdef}
\end{equation}
where the infimum is over piecewise $C^1$ paths $\gamma:[0,1]\to\mathcal M$ with endpoints $q_1,q_2$~\cite{docarmo1992riemannian}. The parameter $t$ describes the path and $\dot\gamma$ is its derivative. The ambient chord obeys
\begin{equation}
 \|q_2-q_1\|\le d_{\mathcal M}(q_1,q_2).
 \label{eq:chordbound}
\end{equation}

Use the fixed wave parameters from \eqref{eq:wavefield} and the global chart
\begin{equation}
 \sigma(u,v)=(u,v,a\sin(ku)+b),\qquad (u,v)\in\R^2.
 \label{eq:wavechart}
\end{equation}
Here $\sigma:\R^2\to\mathcal M$ is the surface parametrization, $u,v$ have length units, $a,b$ have length units and $k$ has inverse-length units. Its induced metric and arc coordinate are
\begin{align}
 ds_{\mathcal M}^2&=(1+a^2k^2\cos^2(ku))\,du^2+dv^2,
 \label{eq:wavemetric}\\
 s(u)&=\int_0^u\sqrt{1+a^2k^2\cos^2(k\zeta)}\,d\zeta.
 \label{eq:wavearc}
\end{align}
The variable $\zeta$ is an integration coordinate and $s(u)$ is accumulated arc length. Since $1\le s'(u)\le\sqrt{1+a^2k^2}$, the map $s:\R\to\R$ is a smooth bijection with smooth inverse. The coordinate change $(u,v)\mapsto(s(u),v)$ is therefore a global isometry to the Euclidean plane. Consequently
\begin{align}
 &d_{\mathcal M}(\sigma(u_1,v_1),\sigma(u_2,v_2))\nonumber\\
 &\qquad=\sqrt{(s(u_2)-s(u_1))^2+(v_2-v_1)^2}.
 \label{eq:wavegeodesic}
\end{align}
Indeed, the isometry preserves the length of every admissible path and bounds it below by the planar chord. The inverse image of that chord attains the bound:
\begin{align}
 u(t)&=s^{-1}((1-t)s(u_1)+ts(u_2)),\nonumber\\
 v(t)&=(1-t)v_1+tv_2,\qquad 0\le t\le1.
 \label{eq:geopath}
\end{align}
For $v_1=v_2$, the distance is $|s(u_2)-s(u_1)|$. The generalized cylinder has zero Gaussian curvature. On a restricted surface patch, the formula applies when the path in \eqref{eq:geopath} remains in the domain.

For uncertain endpoints, let $z_i\in\R^6$ denote endpoint $i$'s log perturbation and define locally $C^6$ chart-coordinate maps $\eta_i(z_i)=(u_i(z_i),v_i(z_i))$, $i=1,2$. The scalar observation is
\begin{equation}
 \psi_{\rm geo}(z_1,z_2)
 =d_{\mathcal M}\bigl(\sigma(\eta_1(z_1)),\sigma(\eta_2(z_2))\bigr).
 \label{eq:geopsi}
\end{equation}
For a vertical-lift model, choose deterministic nominal ambient points $\bar q_i$ and set
\begin{equation}
 \begin{gathered}
 q_i(z_i)=\operatorname{pos}\!\left(\exp(\widehat z_i)[\bar q_i;1]\right),\\
 \eta_i(z_i)=\Pi q_i(z_i),\qquad
 \Pi=\begin{bmatrix}1&0&0\\0&1&0\end{bmatrix}.
 \end{gathered}
 \label{eq:geolift}
\end{equation}
The matrix $\Pi\in\R^{2\times3}$ selects horizontal coordinates, and $\sigma(\eta_i(z_i))$ is the lifted surface endpoint. A nearest-point model uses $\pi_{\mathcal M}(q_i(z_i))$ and is smooth on a tubular neighborhood where the projection is defined.

\begin{corollary}[Two correlated endpoint compositions]\label{cor:geodesic}
Let $G=\SE(3)$ and let each endpoint pose be the composition of two factors. After transport within each composition, use the actual logarithmic coordinates of Section~\ref{sec:validity}:
\begin{equation}
 Z_{i,\epsilon}=\log\!\left(\exp(\epsilon\widehat X_i)
                         \exp(\epsilon\widehat V_i)\right)^\vee,
 \quad i=1,2.
 \label{eq:geoendpointlogs}
\end{equation}
Assume $(X_1,X_2,V_1,V_2)$ is jointly centered Gaussian with a fixed positive semidefinite covariance and the nominal lifted endpoints are distinct. Suppose the actual scalar distance $D_\epsilon$ is measurable, agrees locally with $\psi_{\rm geo}(Z_{1,\epsilon},Z_{2,\epsilon})$, and satisfies
\begin{equation}
 \sup_{0<\epsilon\le\epsilon_0}\E|D_\epsilon|^4<\infty.
 \label{eq:geotail}
\end{equation}
Then Theorem~\ref{thm:surface} gives its mean and variance through fourth degree on $G\times G$, with $O(\epsilon^6)$ remainders and all endpoint cross-covariances retained.
\end{corollary}
\begin{proof}
Set $G^\oplus=G\times G$, $X^\oplus=(X_1,X_2)$ and $V^\oplus=(V_1,V_2)$, where $\oplus$ labels stacked product-group quantities. Its Lie bracket acts componentwise:
\begin{equation}
 [(x_1,x_2),(v_1,v_2)]=([x_1,v_1],[x_2,v_2]).
 \label{eq:geoproductbracket}
\end{equation}
The structure constants have the two original blocks and zero mixed-component brackets, while the input covariance retains cross-endpoint blocks. BCH therefore gives $Z_\epsilon^\oplus=(Z_{1,\epsilon},Z_{2,\epsilon})$. The output algebra has dimension $12$ and its Gaussian latent vector $(X^\oplus,V^\oplus)$ has dimension $24$. The component motion-group bounds imply Assumption~\ref{ass:pose} for the stacked output. Distinct nominal endpoints keep the norm in \eqref{eq:wavegeodesic} away from zero on a sufficiently small neighborhood, making $\psi_{\rm geo}$ locally $C^6$. Condition~\eqref{eq:geotail} supplies Assumption~\ref{ass:observation}, so the scalar theorem applies.
\end{proof}
For the vertical lift, the required distance-moment bound follows from
\begin{equation}
 D_\epsilon\le\sqrt{1+a^2k^2}\,|u_{2,\epsilon}-u_{1,\epsilon}|
                         +|v_{2,\epsilon}-v_{1,\epsilon}|
 \label{eq:geodistancebound}
\end{equation}
and the point bounds of Appendix~\ref{app:localization}.

On the product group, the tuple $(m_2^\oplus,m_4^\oplus,C_2^\oplus,C_4^\oplus,\mathcal T^\oplus)$ is computed from the full stacked covariance. The closure errors follow from Theorem~\ref{thm:closure} with observation $\psi_{\rm geo}$.

For the leading variance, put $\Delta s=s(u_2)-s(u_1)$, $\Delta v=v_2-v_1$ and $d=\sqrt{\Delta s^2+\Delta v^2}>0$. For $\vartheta=(u_1,v_1,u_2,v_2)$,
\begin{equation}
 \nabla_\vartheta d
 =\frac1d(-\Delta s\,s'(u_1),-\Delta v,
                         \Delta s\,s'(u_2),\Delta v)^\trans.
 \label{eq:geodistancegradient}
\end{equation}
For \eqref{eq:geolift}, set $J_i=\Pi[I_3\;-\bar q_i^\wedge]$ and $J_\eta=\operatorname{diag}(J_1,J_2)$. The leading endpoint-coordinate covariance is
\begin{equation}
 \Omega=J_\eta C_2^\oplus J_\eta^\trans.
 \label{eq:geocoordinatecov}
\end{equation}
Here $J_i\in\R^{2\times6}$, $J_\eta\in\R^{4\times12}$, $C_2^\oplus\in\R^{12\times12}$ and $\Omega\in\R^{4\times4}$. The leading distance variance is $\epsilon^2\nabla d^\trans\Omega\nabla d$, evaluated at the nominal endpoints. Cross-endpoint blocks can increase or decrease it. Higher derivatives follow from \eqref{eq:wavearc} and the norm chain rule, including the endpoint pose actions.

An exact limiting case separates correlation from expansion order. Fix $u_1<u_2$ and let $v_{i,\epsilon}=\epsilon U_i$ with $(U_1,U_2)$ jointly centered Gaussian. Define the positive arc separation and transverse-difference variance
\begin{equation}
 \ell=s(u_2)-s(u_1)>0,\qquad
 \tau^2=\operatorname{Var}(U_2-U_1).
 \label{eq:geotransverseparameters}
\end{equation}
These are pure translational endpoint perturbations, so their BCH brackets vanish, but
\begin{equation}
 D_\epsilon=\sqrt{\ell^2+\epsilon^2(U_2-U_1)^2}.
 \label{eq:geotransversedistance}
\end{equation}
Taylor expansion and Gaussian second and fourth moments give
\begin{align}
 \E D_\epsilon&=\ell+\frac{\epsilon^2\tau^2}{2\ell}
                 -\frac{3\epsilon^4\tau^4}{8\ell^3}+O(\epsilon^6),\nonumber\\
 \operatorname{Var}(D_\epsilon)&=\frac{\epsilon^4\tau^4}{2\ell^2}
                                  +O(\epsilon^6).
 \label{eq:geotransverse}
\end{align}
Since $\tau^2=\operatorname{Var}(U_1)+\operatorname{Var}(U_2)-2\operatorname{Cov}(U_1,U_2)$, correlation controls the magnitude of these coefficients. The linearized distance variance is zero, while its fourth-degree coefficient is positive for $\tau^2>0$. Identical transverse errors cancel exactly and leave the distance $\ell$ deterministic.

On a general smooth complete surface without boundary, the distance is smooth away from coincident endpoints and cut-locus pairs. Squared distance gives a smooth observation near coincidence.

The surface parameters remain fixed in this model. Uncertain shape parameters and their correlation with endpoint poses require an augmented input. If the endpoints and surface share a common uncertain rigid placement, isometry invariance gives
\begin{equation}
 d_{T\mathcal M}(Tq_1,Tq_2)=d_{\mathcal M}(q_1,q_2)
 \label{eq:geoinvariance}
\end{equation}
for every rigid transformation $T$. 

\section{Evaluation and Discussion}\label{sec:discussion}
\subsection{Evaluating the Observation Map}
The direct formulas use $A,B,D,P$, while the corrected Gaussian formulas use $(m_2,m_4,C_2,C_4,\mathcal T)$. For repeated observations with fixed nominal pose and joint covariance, only the observation derivatives $g,H,K,\Phi$ need to be recomputed.

\subsection{Computation}\label{sec:evaluationprocedure}
The inputs are the nominal poses, perturbation convention, joint covariance, observation map, and noise amplitude. The moment coefficients can be computed as follows.

\begin{enumerate}
 \item \emph{Frame transport.} Convert any right perturbations to left coordinates, transforming the cross blocks as well as the marginals. Apply the composition transport \eqref{eq:transport}. The resulting $C$ is $\E[XV^\trans]$, with that order of its indices.
 \item \emph{Pose moments.} Construct the arrays $L,Q,R$. The Gaussian pairings then determine the mean and covariance coefficients. Keep each coefficient unscaled and attached to its original nominal pose. Equations~\eqref{eq:quadraticcov} and~\eqref{eq:linearubic} avoid storing a full Wick tensor.
 \item \emph{Mixed moments.} For the direct organization retain $A,B,D,P$. For the equivalent corrected organization retain $\mathcal T$ with $m_2,m_4,C_2,C_4$.
 \item \emph{Observation derivatives.} For a surface field include the point action, not only Cartesian derivatives of the field. Compute through fourth derivative for the mean and through third derivative for the variance. Automatic differentiation or a polynomial jet can be used in place of explicit tensor assembly.
 \item \emph{Moment contractions.} Use Theorem~\ref{thm:surface} directly, or the Gaussian coefficients plus \eqref{eq:correctedmu4}--\eqref{eq:correctedv4}.
 \item \emph{Noise scaling.} Multiply second- and fourth-degree coefficients by $\epsilon^2$ and $\epsilon^4$, include $r_0$ for an absolute residual,. For a nominal shift, use Section~\ref{sec:recenter}.
\end{enumerate}
Numerical quadrature and cubature provide alternative moment approximations~\cite{ito2000gaussian,arasaratnam2009cubature}. For a single scalar observation, direct contraction avoids storing unused tensor entries. For repeated observations with a fixed pose model, the corrected Gaussian form allows the pose coefficients to be reused.

For $n=6$, a dense latent fourth tensor has $12^4$ entries and a dense observation fourth tensor has $6^4$ entries. Sparsity and tensor symmetry reduce storage. Derivative evaluation may dominate the cost for a complex field.

\subsection{Changing the Coordinate Frame}
\begin{proposition}[Equivariance of the retained coefficients]\label{prop:equivariance}
Let $T_0\in G$ be fixed and $J_0=\Ad_{T_0}$. Under $X'=J_0X$, $V'=J_0V$, transform the entire joint covariance accordingly. The local coefficients obey
\begin{align}
 m_j'&=J_0m_j,\qquad C_j'=J_0C_jJ_0^\trans,\quad j=2,4,\\
 \mathcal T'_{abc}&=(J_0)_{ai}(J_0)_{bj}(J_0)_{ck}\mathcal T_{ijk}.
\end{align}
For the same scalar observation written as $\psi'(z')=\psi(J_0^{-1}z')$, its moment coefficients and Gaussian-closure gap coefficients are unchanged.
\end{proposition}
\begin{proof}
The adjoint preserves the bracket:
\begin{equation}
 [J_0x,J_0y]=J_0[x,y].
\end{equation}
Every homogeneous BCH coefficient therefore transforms as $Z_j'=J_0Z_j$. Expectation, centering and multilinearity give the displayed transformations. Each observation derivative transforms with one factor of $J_0^{-1}$ per argument; those factors cancel the corresponding $J_0$ factors in every scalar contraction.
\end{proof}

\subsection{Basic Numerical Validation}\label{sec:basicnumericalvalidation}

We checked the BCH coefficients through degree four by expanding
$\log(\exp(t\widehat X)\exp(t\widehat V))$ directly as a matrix power
series. Seeded Gaussian polynomial tests on $\SO(3)$ and $\SE(3)$
included singular and full-rank joint covariances. We compared the
structure-constant contractions, centered pose coefficients, and scalar
observation coefficients with this separate calculation. The largest absolute residual was
below $10^{-12}$.

For the point-to-plane model of Section~\ref{sec:planeexample}, we used
$a=0.7$, $b=1.1$, $\ell=0.8$, and
$c=\rho\sqrt{ab}$ with $\rho\in\{-0.6,0,0.6\}$, in fixed coordinate
units. The Gaussian comparison used the positive semidefinite completion
in Proposition~\ref{prop:psdcompletion}. The plane variance reference was
the exact trigonometric expression. The Gaussian observation moments were
computed by tensor Gauss--Hermite quadrature, comparing 16 and 24 nodes
per coordinate. Their absolute differences were below $2\times10^{-12}$.

To test the mean correction separately, we also used
$\psi(z)=z_1z_2z_3$. Its direct mean was evaluated from the exact
composed rotation logarithm with 48 and 60 Gauss--Hermite nodes per
input coordinate. The Gaussian cubic mean was evaluated analytically.
Its predicted mean-gap coefficient is $(ab+c^2)/2$; the plane
variance-gap coefficient is $-\ell^2(ab+c^2)/2$.

We used ten amplitudes between $0.02373046875$ and $0.32$ and fitted
log--log error slopes using the five amplitudes at or below $0.075$.
For $\rho=0.6$, the predicted variance and cubic mean-gap coefficients
are $-0.335104$ and $0.5236$. The scaled gaps converge to these values.
Positive and negative correlations give identical curves in these
particular examples because the coefficients depend on $c^2$.

\begin{table}[t]
\centering\small
\caption{Observed error orders for $\rho=0.6$. Errors are measured against
the exact variance or quadrature-refined mean. Gaussian closure applies the complete nonlinear observation to
the completed Gaussian pose model.}
\label{tab:basicvalidation}
\begin{tabular}{@{}lcc@{}}
\toprule Approximation & Predicted & Fitted\\\midrule
Plane variance: Gaussian closure & 4 & 3.986\\
Plane variance: Gaussian + correction & 6 & 5.992\\
Plane variance: direct fourth degree & 6 & 5.994\\
Cubic mean: Gaussian closure & 4 & 3.997\\
Cubic mean: Gaussian + correction & 6 & 6.001\\
\bottomrule
\end{tabular}
\end{table}

The fitted orders agree with the predicted fourth- and sixth-degree errors.

\subsection{Further Validation}
Broader numerical and robotics validation remains future work. The basic tests above verify the predicted asymptotic orders in two low-dimensional observation models. Further studies should assess other joint covariances and geometric observations, compare computational cost with direct propagation, and determine whether the corrections affect robot motion decisions.

Moment accuracy must also be assessed in the decision rule where the approximation is used. For signed clearance with exact mean $\mu>0$ and variance $v$, Cantelli's inequality gives $\Pr\{r\le0\}\le v/(v+\mu^2)$. A bound obtained from approximate moments requires corresponding error control.

\section{Conclusion}\label{sec:conclusion}
For two jointly Gaussian pose perturbations, composition generates a third central-moment coefficient that can affect nonlinear observation moments at fourth degree. We derived this coefficient and the mean and variance terms omitted by moment-matched Gaussian closure. Together with the pose mean and covariance coefficients, it determines all admissible scalar observation moments through fourth degree. The point-to-plane example gives an explicit nonzero variance discrepancy, and the product-group construction extends the formulas to intrinsic distance between correlated endpoints. The numerical tests recover the predicted error orders for the plane variance and cubic observation mean.

\appendices
\section{Localization and Motion-Group Bounds}\label{app:localization}
For Lemma~\ref{lem:localization}, choose a smooth compactly supported cutoff $\chi$ equal to one on a smaller ball inside the domain of $F$. Extend $G(t)=\chi(t)F(t)$ by zero. The tensor map $G^{\otimes j}$ is $C^6$ with bounded derivatives. Its Taylor expansion through degree five has a remainder bounded by $K\|t\|^6$ for some fixed $K$. At $t=\epsilon w$, Gaussian sixth moments bound the expected remainder by $O(\epsilon^6)$; odd-degree coefficients integrate to zero. The derivatives at zero equal those of $F^{\otimes j}$.

For a fixed nonzero Gaussian covariance, the tail probability outside the smaller ball obeys $\Pr\{\|\epsilon w\|>r\}\le K_1e^{-K_2/\epsilon^2}$ for positive constants $K_1,K_2$ and sufficiently small $\epsilon$. A singular covariance is handled by a factorization on its support; the zero-covariance case is immediate. H\"older's inequality bounds the actual-output tail by
\begin{equation}
 \E[\|F_\epsilon\|^j\boldsymbol1_{A_\epsilon}]
 \le (\E\|F_\epsilon\|^p)^{j/p}
       \Pr(A_\epsilon)^{1-j/p},
\end{equation}
where $A_\epsilon=\{\|\epsilon w\|>r\}$ and $\boldsymbol1$ is its indicator. Since $p>j$, this is smaller than every fixed power of $\epsilon$. The bounded cutoff output has the same property. Combining the local Taylor and tail estimates proves the lemma.

For $\SE(3)$, the exponential translation is $J(\phi)\rho$ with
\begin{equation}
 J(\phi)=\int_0^1\exp(s\phi^\wedge)\,ds,
 \qquad \|J(\phi)\|_2\le1.
\end{equation}
Use the matrix operator norm $\|\cdot\|_2$. For a principal rotation vector with $\theta=\|\phi\|\le\pi$, the inverse Jacobian's singular values are $1$ and $\theta/(2\sin(\theta/2))$ twice, with the continuous limit at zero. Thus $\|J(\phi)^{-1}\|_2\le\pi/2$. The composition translation has norm at most $\epsilon(\|\rho_X\|+\|\rho_V\|)$, so its principal-log translation is bounded by $\pi\epsilon(\|\rho_X\|+\|\rho_V\|)/2$, while its rotation is bounded by $\pi$. This proves uniform bounds for every finite moment of $Z_\epsilon$. The planar translation bound is analogous; $\SO(3)$ only needs the rotational bound.

The actual point satisfies
\begin{equation}
 \|q_\epsilon\|\le\|\bar q\|
             +\epsilon(\|\rho_X\|+\|\rho_V\|).
\end{equation}
Polynomial growth of $\varphi$ therefore gives a uniformly bounded fourth residual moment. The same conclusion holds for the Gaussian comparison, whose mean and covariance are bounded as $\epsilon\to0$. Local $C^6$ smoothness follows by composition.

\section{Constructing Geometric Derivatives}\label{app:derivatives}
Let $\mathcal F_j=D^jf(0)$ be the symmetric point derivatives, with deterministic directions $u_i\in\R^6$. The derivative of the exponential gives
\begin{equation}
 \mathcal F_j[u_1,\ldots,u_j]
 =\frac1{j!}\sum_{\pi\in\mathfrak S_j}
 \operatorname{pos}\!\left(\widehat u_{\pi(1)}\cdots
                      \widehat u_{\pi(j)}[\bar q;1]\right),
 \label{eq:pointmulti}
\end{equation}
where $\mathfrak S_j$ is the set of $j!$ permutations. The Taylor series has an additional factor $1/j!$ multiplying $\mathcal F_j[z,\ldots,z]$. For a repeated direction $u=(\rho,\phi)$, the first terms are
\begin{align}
 f(tu)={}&\bar q+t(\rho+\phi\times\bar q)\nonumber\\
 &+\tfrac{t^2}{2}\bigl(\phi\times\rho+\phi\times(\phi\times\bar q)\bigr)+\cdots.
\end{align}

Let $\varphi_j=D^j\varphi(\bar q)$. To write the chain rules, define the point-derivative vectors
\begin{equation}
 \begin{aligned}
 a_i&=\mathcal F_1[u_i],& b_{ij}&=\mathcal F_2[u_i,u_j],\\
 c_{ijk}&=\mathcal F_3[u_i,u_j,u_k],\\
 d_{1234}&=\mathcal F_4[u_1,u_2,u_3,u_4].
 \end{aligned}
\end{equation}
Then
\begin{align}
 D\psi[u_1]&=\varphi_1[a_1],\\
 D^2\psi[u_1,u_2]&=\varphi_2[a_1,a_2]+\varphi_1[b_{12}],\\
 D^3\psi[u_1,u_2,u_3]&=\varphi_3[a_1,a_2,a_3]
       +\varphi_2[b_{12},a_3]\nonumber\\
 &\quad+\varphi_2[b_{13},a_2]+\varphi_2[b_{23},a_1]
       +\varphi_1[c_{123}],\\
 D^4\psi[u_1,u_2,u_3,u_4]&=\varphi_4[a_1,a_2,a_3,a_4]\nonumber\\
 &\quad+\sum_{(ij;k;l)}\varphi_3[b_{ij},a_k,a_l]\nonumber\\
 &\quad+\sum_{(ij;kl)}\varphi_2[b_{ij},b_{kl}]\nonumber\\
 &\quad+\sum_{(ijk;l)}\varphi_2[c_{ijk},a_l]+\varphi_1[d_{1234}].
 \label{eq:chain4}
\end{align}
All $D^j\psi$ are evaluated at zero. The sums contain respectively six pair--singleton--singleton, three pair--pair, and four triple--singleton partitions of $\{1,2,3,4\}$, each counted once. Setting the directions to coordinate vectors gives $g,H,K,\Phi$.

For the plane, $\varphi_1[u]=n^\trans u$ and higher spatial derivatives vanish. For the sphere, put $s=\|\bar q-c\|>0$ and $n=(\bar q-c)/s$. With spatial indices $i,j,k,l\in\{1,2,3\}$ and Kronecker delta $\delta_{ij}$,
\begin{align}
 (\varphi_1)_i&=n_i,\quad (\varphi_2)_{ij}=(\delta_{ij}-n_in_j)/s,\\
 (\varphi_3)_{ijk}&=s^{-2}\bigl(-\delta_{ij}n_k-\delta_{ik}n_j
                      -\delta_{jk}n_i\nonumber\\
 &\hspace{31mm}+3n_in_jn_k\bigr),\\
 (\varphi_4)_{ijkl}&=s^{-3}\bigl[-\delta_{ij}\delta_{kl}
                        -\delta_{ik}\delta_{jl}-\delta_{il}\delta_{jk}\nonumber\\
 &\quad+3(\delta_{ij}n_kn_l+\delta_{ik}n_jn_l\nonumber\\
 &\qquad+\delta_{il}n_jn_k+\delta_{jk}n_in_l\nonumber\\
 &\qquad+\delta_{jl}n_in_k+\delta_{kl}n_in_j)
                  -15n_in_jn_kn_l\bigr].
\end{align}
For the wave, $\theta=k\bar q_1$ and
\begin{align}
 \nabla\varphi_{\rm wave}&=(-ak\cos\theta,0,1)^\trans,\\
 (\varphi_2)_{11}&=ak^2\sin\theta,\quad
 (\varphi_3)_{111}=ak^3\cos\theta,\\
 (\varphi_4)_{1111}&=-ak^4\sin\theta.
\end{align}
All other wave spatial derivatives of order at least two vanish.

\section{Independent Derivation of the Plane Closure Gap}\label{app:plane}
In the model \eqref{eq:planeinput}, the BCH coefficients are
\begin{equation}
 \begin{aligned}
 Z_1&=(U,W,0)^\trans,\qquad Z_2=(0,0,UW/2)^\trans,\\
 Z_3&=(-UW^2,-U^2W,0)^\trans/12,
 \end{aligned}
\end{equation}
and $Z_4=0$. Using $\E U^2W^2=ab+2c^2$, $\E U^3W=3ac$ and $\E UW^3=3bc$ gives
\begin{equation}
 m_2=(0,0,c/2)^\trans,\quad m_4=0,\quad
 C_2=\begin{bmatrix}a&c&0\\c&b&0\\0&0&0\end{bmatrix},
\end{equation}
and
\begin{equation}
 C_4=\begin{bmatrix}
 -(ab+2c^2)/6&-c(a+b)/4&0\\
 -c(a+b)/4&-(ab+2c^2)/6&0\\
 0&0&(ab+c^2)/4
 \end{bmatrix}.
\end{equation}
The nonzero third-central entries are $\mathcal T_{113}=ac$, $\mathcal T_{223}=bc$, $\mathcal T_{123}=(ab+c^2)/2$ and their permutations. For the plane observation,
\begin{equation}
 \psi(z)=-\ell z_2+\tfrac\ell2z_1z_3
              +\tfrac\ell6z_2\|z\|^2+O(\|z\|^4).
\end{equation}
Thus $g=(0,-\ell,0)^\trans$, $H_{13}=H_{31}=\ell/2$, and
\begin{equation}
 K_{ijk}=-\tfrac13(g_i\delta_{jk}+g_j\delta_{ik}+g_k\delta_{ij}).
\end{equation}
In \eqref{eq:gaussianv4}, the four contributions are
\begin{align}
 g^\trans C_4g&=-\ell^2(ab+2c^2)/6,\\
 2g^\trans C_2Hm_2&=-\ell^2c^2/2,\\
 \tfrac12\tr(HC_2HC_2)&=0,\\
 g_iK_{jkl}(C_2)_{ij}(C_2)_{kl}
 &=-\ell^2(ab+2c^2+3b^2)/3.
\end{align}
Their sum is the displayed $v_4^{\rm G}$. Independently, expanding \eqref{eq:exactplane} gives $r_1=-\ell W$, $r_2=0$, and $r_3=\ell(U^2W/2+W^3/6)$. Hence $v_4=2\E[r_1r_3]=-\ell^2(ab+2c^2+b^2)$, confirming both the exact trigonometric expression and the tensor correction \eqref{eq:planegap}.

\section{Mean and Covariance After a Nominal Shift}\label{app:recenter}
Use the local BCH expansion with the second argument $-\mu_\epsilon$, whose leading order is two. Terms contributing through degree four are
\begin{equation}
 \widetilde Z_\epsilon
 =Z_\epsilon-\mu_\epsilon+\tfrac12\ad_{\mu_\epsilon}Z_\epsilon
       -\tfrac1{12}[Z_\epsilon,[Z_\epsilon,\mu_\epsilon]]+O(\epsilon^5).
\end{equation}
By the definition of $\mu_\epsilon$, $\E[Z_\epsilon-\mu_\epsilon]=O(\epsilon^6)$. The degree-four contribution of the expected adjoint term is
\begin{equation}
 \tfrac12[m_2,\E Z_2]=\tfrac12[m_2,m_2]=0.
\end{equation}
The nested-bracket term contributes $-h/12$, so the degree-four coefficient of the shifted mean is $-h/12$. The degree-five coefficient is an odd polynomial of the centered Gaussian input and has zero expectation. Localization then justifies the $O(\epsilon^6)$ remainder.

For centered covariance, write the expansion as $\widetilde Z_\epsilon=\epsilon Z_1+\epsilon^2Y_2+\epsilon^3Y_3+O(\epsilon^4)$, where
\begin{equation}
 Y_2=Z_2-m_2,\qquad Y_3=Z_3+\tfrac12[m_2,Z_1].
\end{equation}
The degree-four covariance coefficient is $\E[Y_2Y_2^\trans+Z_1Y_3^\trans+Y_3Z_1^\trans]$. Relative to the original centered coefficient $C_4$, the change is
\begin{equation}
 \tfrac12\E\bigl[Z_1(\ad_{m_2}Z_1)^\trans
                     +(\ad_{m_2}Z_1)Z_1^\trans\bigr],
\end{equation}
Using $\E[Z_1Z_1^\trans]=C_2$ gives exactly \eqref{eq:shiftcov}. The degree-five raw-second-moment terms are expectations of odd-degree polynomials and vanish; the mean outer product contributes no degree-five term. Localization therefore gives the stated $O(\epsilon^6)$ covariance remainder. Modifying the fourth-degree shift by $-h/12$ cancels the remaining mean but does not affect this covariance coefficient. The parameter-dependent smooth maps used here obey the same cutoff argument; their derivatives and fourth moments are uniformly bounded for sufficiently small $\epsilon$.

\section*{Acknowledgment}
The author thanks Dr. Russell H. Taylor for introducing her to problems in state estimation and uncertainty propagation, for his insightful guidance and discussions, as well as his continued encouragement and unwavering support.

\end{document}